\documentclass{article}
\usepackage{arxiv}
\usepackage[utf8]{inputenc} % allow utf-8 input
\usepackage[T1]{fontenc}    % use 8-bit T1 fonts
\usepackage{hyperref}       % hyperlinks
\usepackage{url}            % simple URL typesetting
\usepackage{booktabs}       % professional-quality tables
\usepackage{amsfonts}       % blackboard math symbols
\usepackage{nicefrac}       % compact symbols for 1/2, etc.
\usepackage{microtype}      % microtypography
\usepackage{lipsum}		% Can be removed after putting your text content
\usepackage{graphicx}
\usepackage{natbib}
\usepackage{doi}
\usepackage{amsmath,amssymb,amsfonts}%

\title{Interconnectedness enhances robustness under mode-specific disruptions that diminishes during concurrent failures in multimodal transit systems}

\author{ \href{https://orcid.org/0009-0006-7093-9672}{\includegraphics[scale=0.06]{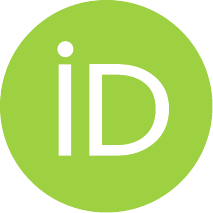}\hspace{1mm}Danish Mansoor Tantary}\\
	Sustainability and Data Sciences Laboratory, Civil and Environmental Engineering\\
	Northeastern University\\
	Boston, MA 02115 \\
	\texttt{mansoor.d@northeastern.edu} \\
    \And
\href{https://orcid.org/0000-0001-6689-6856}{\includegraphics[scale=0.06]{orcid.pdf}\hspace{1mm}Raviraj Dave} \\
	Sustainability and Data Sciences Laboratory, Civil and Environmental Engineering\\
	Northeastern University\\
	Boston, MA 02115 \\
	\texttt{r.dave@northeastern.edu} \\
 \And
\href{https://orcid.org/0009-0008-7550-8120}{\includegraphics[scale=0.06]{orcid.pdf}\hspace{1mm}Dongqin Zhou} \\
	The Institute for Experiential AI\\
	Northeastern University\\
	Boston, MA 02115 \\
	\texttt{d.zhou@northeastern.edu} \\
 \And
\href{https://orcid.org/0000-0002-4292-4856}{\includegraphics[scale=0.06]{orcid.pdf}\hspace{1mm}Auroop R.~Ganguly}\thanks{Corresponding author} \\
	Sustainability and Data Sciences Laboratory, Civil and Environmental Engineering\\
    The Institute for Experiential AI\\
	Northeastern University\\
	Boston, MA 02115 \\
    Pacific Northwest National Laboratory, Richland, WA\\
	\texttt{a.ganguly@northeastern.edu} \\
}

 \renewcommand{\shorttitle}{\textit{arXiv} Template}

\begin{document}
\maketitle

\begin{abstract}
	{The likelihood of transit systems being disrupted by urban flooding is increasing, particularly amid climate change and ongoing urbanization. Flood disruptions can cascade across modes and reduce system-wide connectivity. Despite recent advances in transportation resilience, most flood–transit assessments have overlooked compound hazards and their resulting dynamic disruption. Here we examine how interconnectedness shapes robustness and recoverability of a multimodal (subway-bus) transit system under dynamic compound flooding, using the Massachusetts Bay Transportation Authority (MBTA) transit system as a case study. Our results show that multimodal coupling enhances robustness under mode-specific disruptions, whereas this advantage  disappears when both modes are disrupted concurrently. Passenger losses are likewise lower in the multimodal system under isolated flood hazards, which however rise by 82\% under compound flooding. Further, targeted restoration substantially outperforms random restoration during post-perturbation recovery, yielding several-fold higher performance gains by prioritizing key passenger corridors. These findings offer broader guidance for flood-resilient transit planning in cities facing future urban flood risk.}
\end{abstract}

% keywords can be removed


\section{Introduction}
Cities and urban areas continue to concentrate people, jobs, and essential services \cite{pandey2025rising}. More than 55\% of the world’s population currently lives in urban areas, and this share is projected to reach 68\% by 2050, adding billions of residents to urban systems \cite{shukla2022climate,liotta2025debate}. As urban populations and economic activity expand, urban transportation systems become increasingly central to connecting people to employment, services, and social opportunities, and to sustaining the functioning of other critical infrastructure systems. At the same time, these systems face growing operational and maintenance pressures driven by increasing travel demand, congestion \cite{zeng2025unveiling}, and aging infrastructure \cite{ASCE_IRC_2025}. Climate driven extremes exacerbate these chronic stresses by introducing acute disruptions to mobility that can cascade into economic losses and reduced access to essential services \cite{adshead2024climate}. Among these extremes, flooding is especially consequential, as reflected in global estimates indicating that approximately 7.5\% of road and rail assets are exposed and that expected annual direct damages to transport infrastructure range from 2.8 to 20 billion dollars, with surface and river flooding responsible for most losses \cite{koks2019global}. Implications are especially acute in urban areas, where drainage systems can be overwhelmed during flooding. As roads become submerged, routes stall, and disruptions can quickly cascade into missed trips and delayed services \cite{kasmalkar2020floods}, culminating in city wide accessibility loss \cite{loreti2022local}. However, coastal urban regions often face multiple overlapping flood drivers arising from the concurrency of extreme rainfall, river surges, and elevated tide levels, which can generate inundation extents and depths that single driver or simple summed hazard approaches frequently misrepresent \cite{dave2025local}. Accordingly, assessing risk requires linking compound inundation patterns to network level mobility outcomes, in order to characterize system wide disruption rather than limiting analysis to asset level exposure and direct damages.

Transport network resilience, i.e. the ability to withstand disruption and recover functionality, is often assessed through structural and/or functional approaches \cite{gu2020performance, logan2022risk, gao2016universal, dong2023characterizing, zhou2019resilience, yin2023integrated}. From a structural perspective,  network-science methods characterize vulnerability using topological metrics such as giant connected component size \cite{yadav2020resilience,xu2023interconnectedness}, shortest-path structure \cite{martello2021evaluation, massobrio2024topological}, and the concentration of critical corridors captured by centrality and cascade processes \cite{chen2025cascading, buldyrev2010catastrophic}. From a functional perspective, agent-based simulation frameworks and numerical traffic assignment models are often used to model traveler behaviors under disruption, including mode choice, route switching, and congestion dynamics \cite{pyatkova2019assessing,li2025adaptive, yin2023integrated, ganin2019resilience, lu2024traffic}. These approaches capture operational adaptation and have informed traffic-management strategies during disruptive events. Early research predominantly focused on unimodal systems in isolation, such as road networks under congestion or flood-related closures \cite{dave2025local, kasmalkar2020floods, dong2023characterizing, yin2023integrated}, rail systems under natural and/or manmade disruptions \cite{martello2021evaluation, bhatia2015network, massobrio2024topological, zhang2024analysis, yadav2020resilience}. Collectively, these studies established that network impacts can be strongly nonlinear: disabling a small subset of high-leverage links can produce abrupt system-wide degradation even when the flooded or failed footprint is spatially limited \cite{bhatia2015network,yadav2020resilience}. 

As transport systems become more interdependent, resilience of multimodal transit has been gaining traction, from its design and operations to recovery \cite{auad2021resiliency, jin2014enhancing, xu2023interconnectedness, liu2024resilience, li2025adaptive, li2025flood, sun2020multimodal, yang2025assessment}. Urban travelers often switch across modes in response to disruption severity, service availability, and perceived convenience \cite{li2025adaptive, xu2023interconnectedness}, so system performance depends on connectivity within and between layers---a coupling that unimodal models cannot capture. Recent studies have begun to quantify how interconnected subsystems respond collectively to external disruption \cite{li2025adaptive,xu2023interconnectedness, li2025flood, liu2023resilience}. For example, it was shown in \cite{xu2023interconnectedness} that multimodal interconnection can improve resilience by reducing topological vulnerabilities, increasing attack tolerance, and enhancing post-disruption interoperability. At the same time, interconnection introduces a fundamental duality: while integration can provide redundancy through cross-mode alternatives, it can also increase the potential for cascade-like failures when disruptions are correlated across layers \cite{yin2022structural, yang2025assessment, ma2019cascading, wang2023novel, zhang2022exploring}. Building on this perspective, in \cite{li2025adaptive, li2025flood}, an agent-based multimodal traffic model was coupled with a compound-failure framework to quantify adaptive capacity through mode shifts and route-switching behavior. Despite these advances, however, multimodal transit resilience under realistic flood scenarios remains poorly characterized, especially for compound flooding \cite{yadav2020resilience,bhatia2015network,martello2023estimating,li2025adaptive,li2025flood}. First, many multimodal infrastructure studies evaluate robustness through abstract failure experiments (random or targeted removals) that are not tied to inundation physics, making it difficult to interpret results as flood impacts \cite{xu2023interconnectedness}. Second, when flooding is modeled explicitly, it is often represented as a single-driver harzard with a static return-period footprint \cite{li2025adaptive}, which cannot capture the time-evolving and spatially correlated co-exposure that compound hazards introduce \cite{dave2025local,maymandi2022compound}. Third, existing frameworks rarely couple hazard evolution with the temporal dynamics of passenger demand, even though ridership peaks can strongly modulate passenger-serving impacts \cite{bi2024assessing}. Together, these limitations restrict our ability to evaluate how widespread inundation during compound flooding can simultaneously disrupt rail guideways and the road segments supporting bus service, reducing the redundancy that interconnection would otherwise provide.

\begin{figure}[h!] \centering \includegraphics[width=1\columnwidth,height=23cm]{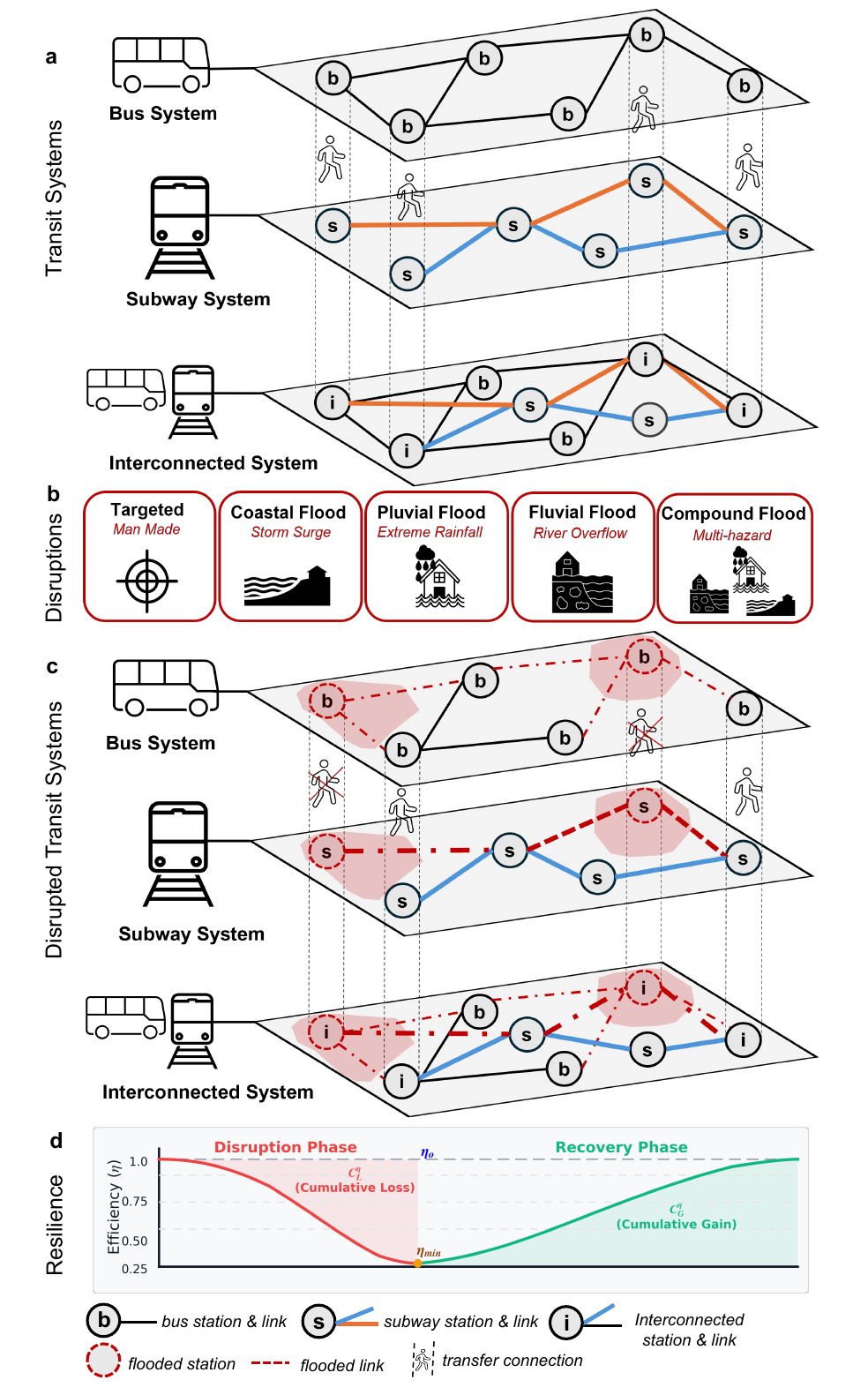}  \caption{}

\label{fig:1} \end{figure}

To address these gaps, we develop a passenger-centric resilience framework that couples dynamic flood disruption with multimodal transit connectivity. We perform hydrodynamic simulations of single-driver hazards (hereafter termed isolated floods) including pluvial, fluvial, and coastal flooding, as well as compound flood events and evaluate their impacts on an interconnected multimodal (bus–subway) system, for which we adopt the Massachusetts Bay Transportation Authority (MBTA) transit system as a case study. Additionally, we consider dynamic passenger ridership demands that enable hourly evaluation of passenger-serving performance and recovery under progressive link disruption and restoration (see Fig. \ref{fig:1}). Specifically, our study addresses three key research questions: (a) How does interconnectedness shape vulnerability and recoverability in multimodal transit networks under realistic flooding? (b) How do flood hazard characteristics shape service and ridership impacts? (c) What restoration approaches are most effective across disruption scenarios?

Our analysis of the MBTA transit system in the Greater Boston metropolitan area shows that interconnectedness substantially buffers anthropogenic and flooding (synthetic single-mode) disruptions that are localized and affect only a single transportation mode by preserving cross-mode substitution. However, this benefit collapses under concurrent disruptions, especially under widespread flooding, when road corridors, rail guideways, and transfer hubs are impaired simultaneously. Further, we show that targeted recovery strategies are significantly more effective than random repair for post-flood restorations as the former prioritizes key passenger corridors. This work advances passenger-centric assessment of multimodal transit resilience and supports recovery decision making for transit authorities and emergency managers (with example actions including bus-bridging  \cite{jin2014enhancing} and rapid reopening of high-leverage corridors and transfer connections).

\section*{Results}\label{sec2}

\subsection*{Topology-based failure and recovery}

\begin{figure}[h!] \centering \includegraphics[width=1\columnwidth,height=20 cm]{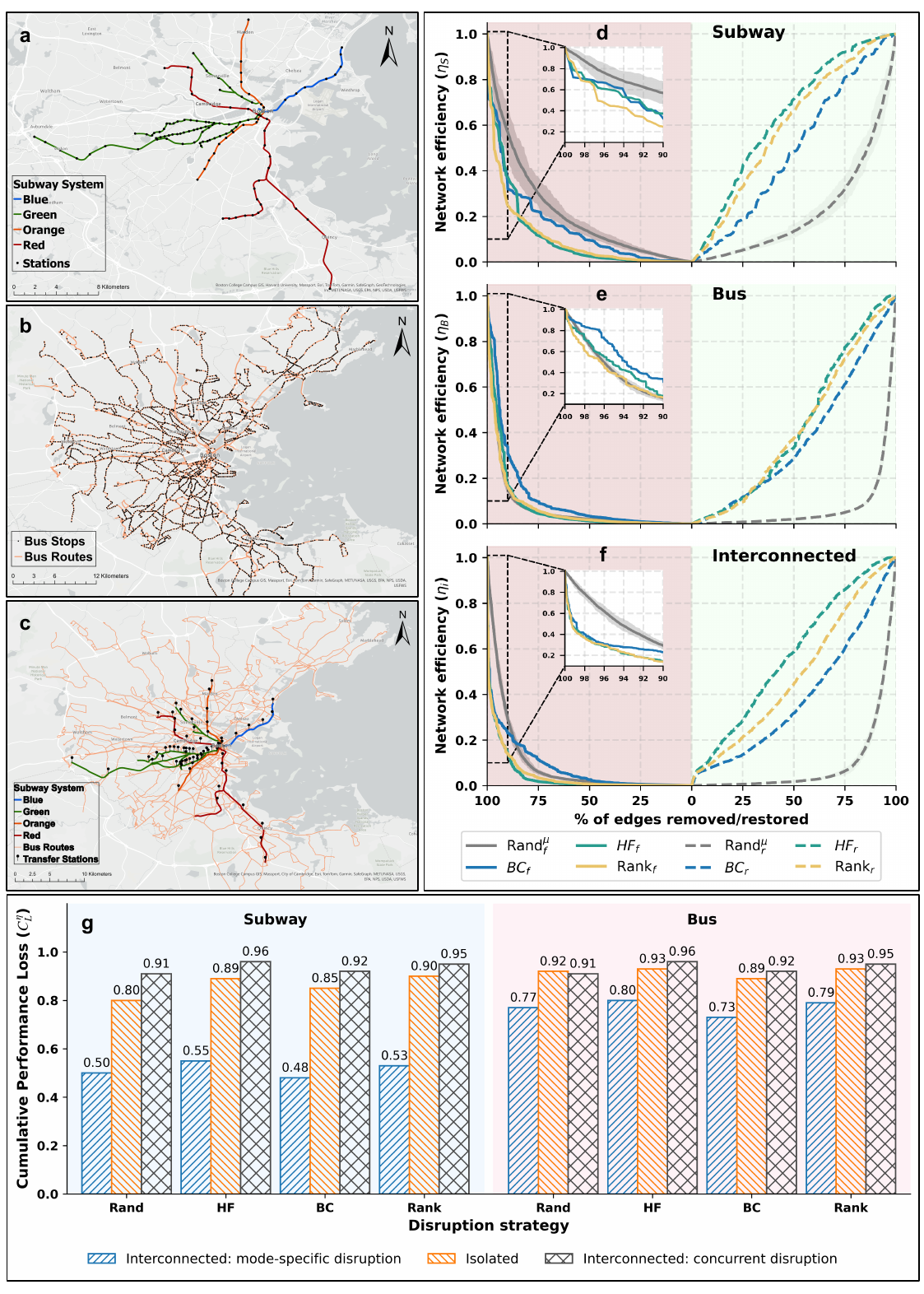} \caption{}

\label{fig:2} \end{figure}

Structures of the MBTA transit systems are shown in Figure ~\ref{fig:2}a-c. The rapid-transit (subway) system is relatively small and centralized, consisting of four lines (Red, Green, Blue, and Orange) with 118 stations (nodes) and 238 track segments (edges) (Fig. \ref{fig:2}a). Here, we use subway and rail interchangeably. Despite its compact size, the subway system serves approximately half a million passengers on a daily basis \cite{ massdot_fall2024_mbta_rail_ridership_hour_route_stop} (Fig. {S1}) and connects many critical facilities (including Logan International Airport, major hospitals and business centers). In contrast, the bus system is substantially larger, comprising 3,553 stops and 6,570 edges across 130 routes  (Fig. \ref{fig:2}b) and serves around 300,000 passengers daily \cite{massdot_mbta_bus_ridership_timeperiod_season_route_line_stop_fall} (Fig. {S1}). Bus routes extend connectivity to outlying neighborhoods and bring passengers to the heart of the subway network, so the two systems operate as a coordinated multimodal system. Both subway and bus systems are represented as directed networks. By coupling these layers through 198 transfer edges linking bus stops to subway stations (see Methods), we obtain an interconnected system that combines a sparse, high-capacity subway backbone with a dense surface bus network (Fig. \ref{fig:2}c). The structural contrast between the subway and bus network system is reflected in their topological characteristics, as captured by the node degree and flow strength distributions (Fig. {S2}) (where strength is defined as the node’s weighted degree, based on passenger-flow). 
Subway stations have a limited degree spread, with a small set of high-degree interchange stations where two or more lines intersect. These hubs, such as Downtown Crossing, exhibit both high degree and high strength, reflecting intense passenger flows and frequent transfers between lines. The bus layer, by comparison, displays a broader and more heterogeneous degree distribution, dominated by many low-degree stops but with a long tail of high-degree hubs corresponding to major terminals. Together, these patterns suggest that multimodal connectivity is concentrated around a limited number of interchange nodes in the subway layer, while being diffusely supported by numerous local connectors in the bus layer. From a network perspective, the subway acts as a primary backbone and the bus system as a set of distributed feeders, making the layers structurally complementary and jointly supportive for maintaining citywide connectivity.

We examine the resilience of individual and interconnected multimodal transit systems under progressive edge removal and addition, using random and targeted strategies (based on high flow (HF), betweenness centrality (BC), and rank; see Methods). Targeted failure based on high flow is dependent on passenger ridership information, and without loss of generality we adopt morning peak ridership. The system performance is evaluated using network efficiency (see Methods). Failure and recovery patterns of the three systems (subway, bus, and multimodal) are shown in Fig. \ref{fig:2}d-f, where distinct profiles can be observed. In the subway system, targeted failures rapidly degrade performance (Fig. \ref{fig:2}d), for instance removing only 10\% of edges (24 out of 238) reduces network performance (\(\eta_{\mathrm{S}}\)) by $\sim$75\% for rank-based removal and  $\sim$68\% for high-flow and betweenness-based removal, whereas the mean performance loss under random failure is $\sim$40\% and displays much larger variability. These suggest a small fraction of strategically important links can nearly collapse the subway layer. The bus network, which is much larger and spatially more dispersed, shows an even more acute fragility pattern. Removing 10\% of edges (657 out of 6,570) decreases performance by $>$80\% under targeted strategies (Fig. \ref{fig:2}e), except betweenness centrality in which the performance loss (\(\eta_{\mathrm{B}}\)) is $\sim$65\%. Strikingly, random failures produce a comparably large performance loss of $>$80\% with 10\% edge removal. Although the bus network has high local coverage, this does not imply functional redundancy in connectivity: key connector links are dispersed, and random removals often disrupt paths that support system-wide connectivity. The multimodal system exhibits a mixed failure profile (Fig. \ref{fig:2}f): targeted removals produce a rapid, subway-like performance collapse, whereas random failures are more damaging than in the subway alone but less severe than in the bus network. Direct comparison across layers is complicated by the large differences in network size (10\% removal corresponds to 24, 665, and 677 edges in the subway, bus, and multimodal systems, respectively). However, across all three systems, targeted strategies consistently expose strong structural fragility.

During recovery, we reintroduced edges using the same strategies used during failure. Across all systems, targeted recovery substantially outperforms random restoration in rebuilding network performance (Fig. \ref{fig:2}d-f). High-flow-based recovery consistently produces the largest cumulative recovery gains ($C_G^{\eta}$), with rank-based and betweenness-based strategies also clearly outperforming random restoration (Table. {S1}). The contrast is especially strong in the bus and multimodal systems, where targeted recovery yields several-fold larger gains than random repair (Table. {S1}). For the bus system, random restoration is clearly insufficient, even though random failures can be highly damaging (Fig. \ref{fig:2}e). In the interconnected multimodal system, the recovery curve exhibits a two-stage pattern (Fig. \ref{fig:2}f). In the first phase (up to 2.14\% of edges restored), performance (\(\eta_{\mathrm{M}}\)) increases steeply because early restorations are overwhelmingly subway links (e.g., 95.3\% of links restored in this phase are subway edges under high-flow recovery).In the second phase, restoration shifts toward bus links, and performance improves more gradually. This is expected because the subway backbone carries larger passenger flows and therefore receives higher weight in the passenger-weighted efficiency metric (Fig. {S2}). Subsequently, recovery transitions to a slower, bus-like phase as an increasing share of lower-flow surface bus links is reintroduced. Although all three systems are fully restored by the end of the recovery process, the subway exhibits the highest cumulative recovery gain, followed by the multimodal (bus and subway) and bus systems (Table. {S1}), indicating the strongest recovery performance over the restoration trajectory. However, this result should be interpreted as a relative comparison within the adopted framework, rather than as a size-independent absolute measure. Taken together, these observations show that the transit systems can be both highly fragile to targeted disruptions and highly recoverable, but only when recovery prioritizes functionally important edges rather than reopening edges in arbitrary order.

\subsection*{Robustness of interconnected multimodal transit system under mode-specific and concurrent disruptions} 

To quantify how interconnectedness in multimodal affects resilience under anthropogenic disruptions, we compared cumulative performance loss ($C_L^{\eta}$) in isolated unimodal subway and bus systems with losses observed when the same mode-specific edges are removed from the multimodal system (Fig. \ref{fig:2}g). Across random and targeted edge removal, the multimodal system exhibits substantially lower loss under mode-specific disruption than the corresponding unimodal system, indicating that coupling improves resilience when one mode is perturbed while the other remains functional. For the subway, isolating rail-only disruptions in the interconnected system reduces loss from 0.80–0.90 (in unimodal) to 0.48–0.55 (multimodal mode-specific disruption), corresponding to a 0.32–0.37 reduction in cumulative loss depending on the failure strategy. For the bus system, the reduction is smaller but consistent: loss decreases from 0.89–0.93 (unimodal) to 0.73–0.80 (multimodal mode-specific disruption), a 0.13–0.16 reduction across strategies. These results show that multimodal coupling provides a buffer for targeted disruptions to a single transportation mode, which is stronger for subway perturbations than for bus perturbations. In contrast, when anthropogenic disruption affects both modes simultaneously (concurrent disruption), losses are high in interconnected multimodal system (0.91–0.96 across strategies) and exceed the corresponding mode-specific disruption losses. This indicates that the disruption buffer from interconnectedness is contingent to mode-specific failures; when both layers are compromised, the redundancy enabled by interconnectedness is largely removed (Fig. \ref{fig:2}g).

\subsection*{Transit exposure to spatiotemporal flooding} 

\begin{figure}[h!] \centering \includegraphics[width=1\columnwidth]{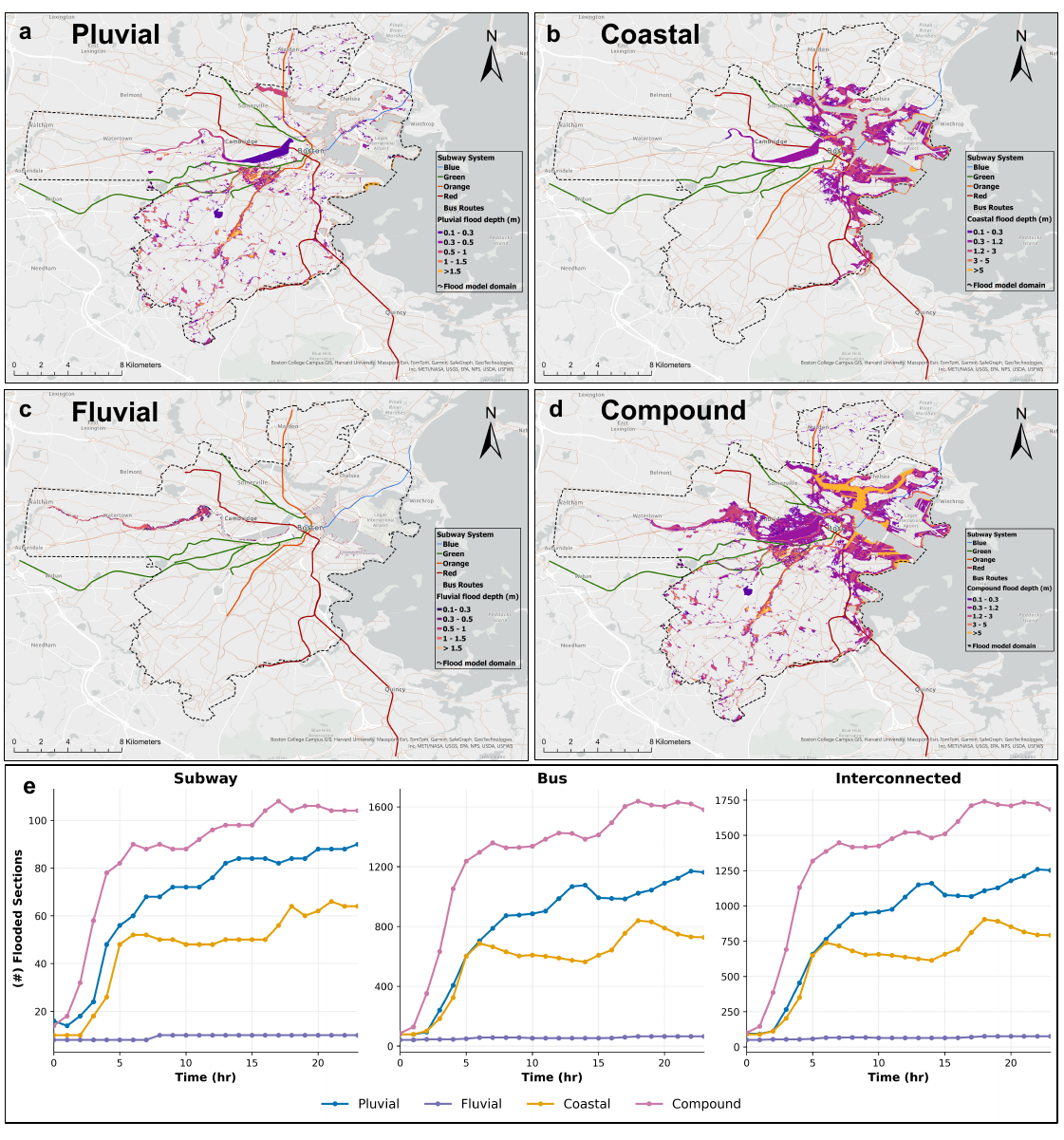} 
\caption{}

\label{fig:3} \end{figure}

Flood hazards are particularly consequential for multimodal transit because inundation can impair both bus and subway operations simultaneously, limiting cross-modal substitution and amplifying passenger impacts. We therefore simulate time-varying inundation under a 100-year recurrence interval and distinguish localized exposure (corridor-constrained inundation) from spatially extensive events that overlap dense urban cores. Spatial inundation patterns of pluvial, coastal, fluvial, and compound floods across the Greater Boston metropolitan area  are shown in Fig. \ref{fig:3}a-d. Pluvial flood (Fig. \ref{fig:3}a), driven by extreme rainfall, generates widespread shallow to moderate flooding, reflecting constrained storm‑drain capacity in low-lying urban catchments \cite{dave2025local,tran2024connectivity}. In contrast, coastal flooding is largely confined along the shoreline and tidally influenced downstream river reaches (Fig. \ref{fig:3}b), with backwater effects propagating upstream \cite{sweet2018patterns,shariee2020backwater}. This pattern substantially increases exposure of critical assets, including Logan International Airport and nearby rail–road corridors that provide airport access. Recent observations also indicate that coastal “high-tide” flooding is becoming more frequent in Boston, with projections suggesting a further increase to roughly 50–70 flood days per year by mid-century \cite{chen2021impacts}. Sea level rise elevates baseline water levels and make routine tides and storm-driven surges more likely to overtop low-lying infrastructure \cite{martello2023estimating}. Fluvial flood is comparatively localized (Fig. \ref{fig:3}c), largely confined to narrow bands along the Charles River with limited over-bank flooding into neighboring areas (e.g., parts of Cambridge and Watertown). Compound flood, which captures the non-linear hydrodynamic interactions among pluvial, coastal, and fluvial drivers (see Methods), produces the most extensive and deepest flood inundation (Fig. \ref{fig:3}d). Interior neighborhoods and coastal corridors are inundated simultaneously with water depths exceeding 3 meters at some locations. These patterns differ markedly from the simple superimposition of individual hazards \cite{maymandi2022compound}.

To quantify flood impacts on transit systems, we classify rail and road segments as impassable when water depth exceeds 0.3m \cite{martinez2017new} (see Methods). We then track the network exposure by cumulating the hourly number of edges experiencing flooding throughout the 24-h event window (Fig. \ref{fig:3}e). In the subway network, exposure is minimal under the fluvial flood with $\sim$10 flooded edges, but rises sharply under pluvial and coastal forcings, which inundate up to $\sim$85 and $\sim$65 track segments, respectively, i.e. approximately 35\% and 27\% of the system. Compound flooding is most severe, exceeding 100 flooded subway edges at peak ($\sim$40–45\% of all track segments). The bus system exhibits larger absolute exposure because of its large size and spatial spread. At peak, pluvial flooding inundates $\sim$1,200 of $\sim$6,500 route segments ($\sim$18\%), coastal events flood $\sim$800 segments ($\sim$12\%), and compound events reach $\sim$1,600 flooded edges ($\sim$24\%). Fluvial flooding again has the smallest footprint, affecting fewer than 100 bus segments. When both modes are considered jointly, the interconnected system shows an approximately additive response (Fig. \ref{fig:3}e), with flooded-edge counts up to $\sim$1,750 edges under compound flooding (about a quarter of the interconnected system size). Across all three systems, compound floods consistently produce the largest and fastest growth in exposure, whereas pluvial and coastal floods show more gradual accumulation of inundated links. These patterns indicate flood exposure of the MBTA transit systems is dominated by compound events, which highlights the need to incorporate compound flood hazards and their temporal evolution into vulnerability assessments and adaptation planning for transit systems. 

\subsection*{Flood-induced failure and targeted restoration}  

\begin{figure}[h!] \centering \includegraphics[width=1\columnwidth]{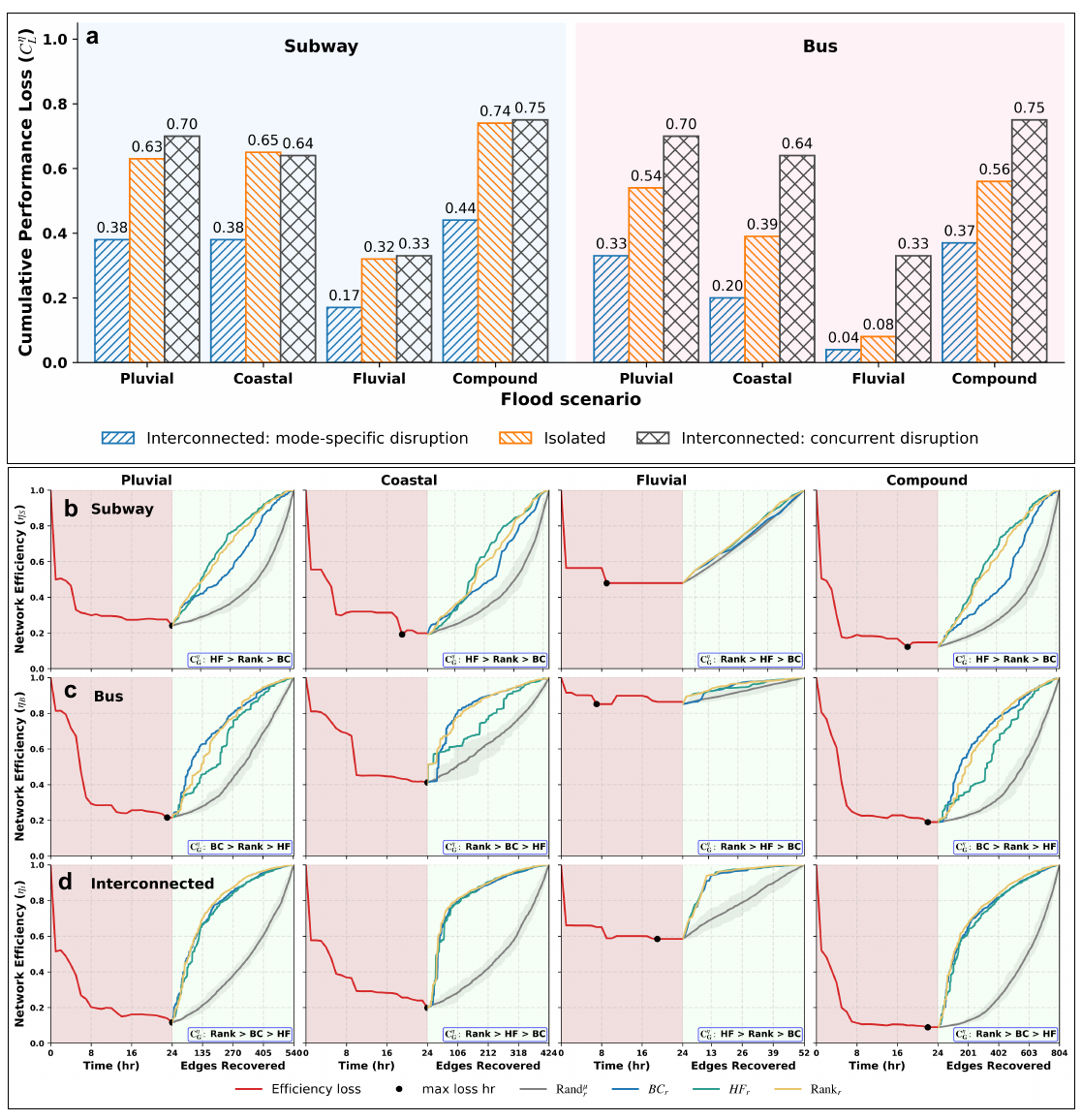} 
\caption{}

\label{fig:4} \end{figure}

Here we evaluate transit systems robustness under disruptions driven by pluvial, coastal, fluvial, and compound flooding, with cumulative performance losses ($C_L^{\eta}$)  presented in Fig. \ref{fig:4}a (see Fig. \ref{fig:1}g for diagram explanations). Under the synthetic mode-specific flooding scenario, in which flooding disrupts only subway or bus edges while the other mode remains intact (i.e., multimodal: mode-specific disruption scenario, interconnectedness again reduces cumulative performance loss relative to isolated unimodal operation. For both subway and bus systems, the reduction of cumulative performance loss is significant, ranging from 40\% to 47\% for subway and  34\% to 50\% for bus, across all types of floods. These results indicate that cross-modal rerouting and shared accessibility in the coupled system provide a consistent “backup pathway”, reducing the system performance loss relative to isolated unimodal operation \cite{zhang2024analysis,xu2023interconnectedness}. A scenario where flooding affects both modes within the multimodal interconnected system is also included in Fig. \ref{fig:4}a; see multimodal: concurrent disruption scenario. Cumulative losses in this scenario are consistently higher than other scenarios, across all flood types. Also, the loss increases with the flood extent: from 0.33 under fluvial flooding (with localized exposure footprint) to 0.64 (coastal), 0.70 (pluvial), and 0.75 (compound, with the most spatially extensive flood footprint). These suggest the cross-modal backup pathways diminish sharply under concurrent disruption from spatially widespread coastal, pluvial, and especially compound flood.

To understand how to effectively restore transit systems, we perform a recovery analysis with the results shown in Fig. \ref{fig:4}b-d. For each flood type and transit system, we plot the failure trajectory over 24 hours, where, without loss of generality, morning peak ridership is assumed to calculate the network performance. Maximum performance losses are identified and denoted with black dots, from which we simulate system recovery by progressively adding back flooded edges using four restoration strategies (see Methods). As shown, across all flood types and systems, targeted restoration strategies consistently outperform random restoration, producing much steeper recovery curves (Table. {S1}). The main exception is the subway under fluvial flooding, where random recovery performs comparably to targeted restoration because only a limited number of edges must be restored, making mean random recovery trajectory closer to the targeted case. These suggest targeted strategies can rebuild network performance swiftly by restoring a subset of important edges, whereas random restoration requires substantially more repairs (thus more time and resources) for comparable performance. In the unimodal subway system  (Fig. \ref{fig:4}b), restoring high‑flow edges yields the largest cumulative performance gains for three of the four flood types, with rank‑based repair performing slightly better under fluvial flooding where damage is concentrated on a smaller set of links along the river corridor. In the bus system (Fig. \ref{fig:4}c), betweenness‑based repair is most effective under pluvial and compound flooding when a large number of arterial road segments are simultaneously disrupted. Rank‑based recovery is marginally superior under coastal and fluvial flooding, when damage is more spatially localized and restoration of high-flow or high-betweenness edges yields greater recovery gains. These patterns are consistent  with prior work showing that restoring high‑betweenness (or otherwise central) links can accelerate functional recovery in road and transit systems \cite{bhatia2015network,massobrio2024topological}. In the interconnected multimodal system (Fig. \ref{fig:4}d), rank‑based restoration consistently yields the highest performance across all scenarios, reflecting the need to jointly prioritize the restoration of high-flow rail segments and key bus corridors 

\subsection*{Ridership losses during flood disruption}

\begin{figure}[h!] \centering \includegraphics[width=1\columnwidth]{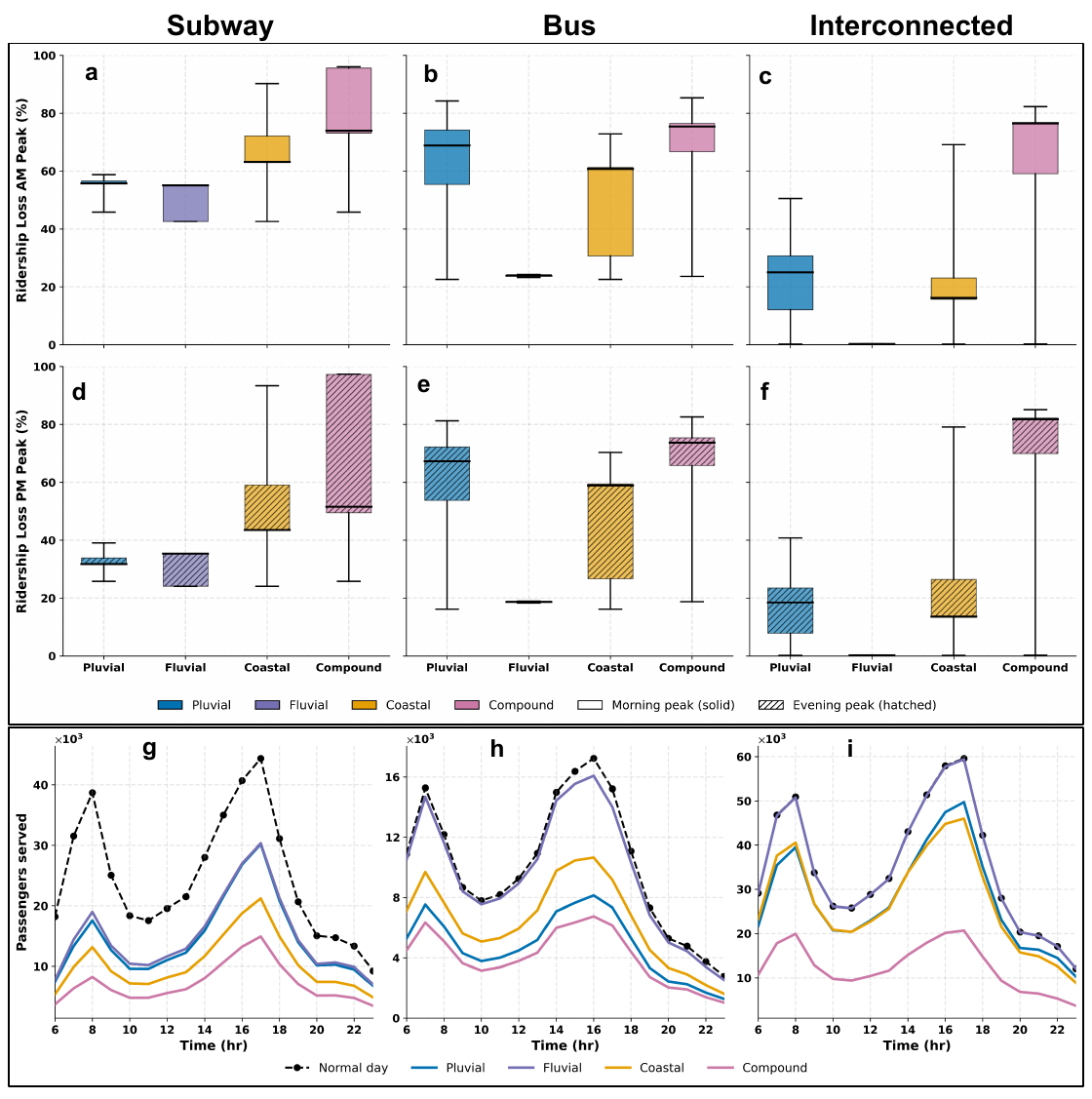} 
\caption{}

\label{fig:5} \end{figure}

Here we quantify flood impacts on transit systems by estimating ridership losses (expressed as percentage decrease; see Methods) during morning (Fig. \ref{fig:5}a-c) and evening peaks (Fig. \ref{fig:5}d-f). In the subway system, median passenger losses during the morning peak are 55\% and 56\% under fluvial and pluvial flooding respectively, rises to 63\% under coastal flooding, and exceeds 74\% under compound flooding, with several hours exhibiting losses above 90\% (Fig. \ref{fig:5}a). Evening-peak losses are slightly smaller but remain substantial, with typical losses of 32\% and 35\% under pluvial and fluvial flooding, respectively, and 44\% and 52\% under coastal and compound flooding, respectively (Fig. \ref{fig:5}d). Under coastal and compound hazards, occasional hours approach $\sim$90\% loss. The bus network showed a wider distribution of ridership losses across flood types. Fluvial flooding had a comparatively modest effect, with median losses of 24\% during the morning peak and 19\% during the evening peak. By contrast, pluvial and coastal flooding caused substantially larger reductions, with median losses of 69\% and 61\% in the morning peak and 67\% and 59\% in the evening peak, respectively. Compound flooding produced the greatest disruption, increasing median losses to 75\% in the morning peak and 74\% in the evening peak (Fig. \ref{fig:5}b, e). In the multimodal system, passenger losses are substantially lower under pluvial, fluvial, and coastal flooding than in the isolated-mode cases, but compound flooding produces markedly higher losses. Fluvial flooding results in near-zero median losses in both peaks ($<$1\%), whereas pluvial and coastal flooding lead to relatively modest reductions of 25\% and 16\% in the morning peak and 18\% and 14\% in the evening peak, respectively. By contrast, compound flooding causes severe disruption, with median losses increasing to 76\% in the morning peak and 82\% in the evening peak (Fig. \ref{fig:5}c, f).These results show that multimodal interconnection can mitigate ridership losses under fluvial, pluvial, and coastal flooding, but its buffering capacity is greatly reduced under compound flooding, when passenger losses remain high despite network interconnection.

To express passenger impacts in absolute terms, Figure. \ref{fig:5}g-i shows the number of passengers served each hour under normal conditions and under each flood scenario. On a typical weekday, the subway carries approximately 0.5 million riders (Fig. {S1}), with about 39,000 passengers during the morning peak and 44,000 during the evening peak  (Fig. \ref{fig:5}g). The bus system carries approximately 0.3 million passengers (Fig. {S1}), with about 15,000 passengers during the morning peak and 17,000 during the evening peak  (Fig. \ref{fig:5}h). Viewed jointly, the multimodal system serves about 54,000 and 61,000 passengers during the morning and evening peaks, respectively (Fig. \ref{fig:5}g-i, black dashed lines). Under fluvial flooding, served passenger volumes remain close to baseline in the bus and multimodal systems, whereas subway peak-hour service is reduced by roughly one-half. Pluvial and coastal flooding lead to larger declines across all three systems, with the subway showing the strongest reductions and the multimodal system retaining higher served passenger volumes than either isolated mode. Compound flooding produces the large scale disruption, reducing served passengers in all systems and substantially lowering peak-hour service even in the multimodal case. Overall, the interconnected multimodal system retains more served passengers under isolated flood (fluvial, pluvial, and coastal) events, but this advantage is greatly reduced under compound flooding.

Urban mobility in Greater Boston is inherently multimodal, with MBTA bus and subway services functioning as an interconnected system through transfers and shared passenger demand, so system fragility cannot be fully captured by analyzing either mode in isolation. Here we examine the resilience of an interconnected multimodal MBTA transit system impacted by isolated (fluvial, pluvial, coastal) and compound flood hazards. Our results show that multimodal interconnection improves robustness when disruptions affect only one mode, but this advantage weakens sharply under concurrent-disruptions that affect both modes simultaneously. Under anthropogenic topological failure, the multimodal system consistently exhibits lower mode-specific performance loss than the corresponding unimodal system. Specifically, when subway edges are removed, the multimodal system shows a 37.5–41\% reduction in performance loss relative to the unimodal subway system, whereas under the analogous removal of bus edges, the reduction is 14–18\% relative to the unimodal bus system. This mode-specific buffering persists under synthetic flood scenarios designed to disrupt only one mode at a time, with cumulative loss systematically reduced across fluvial, coastal, pluvial, and compound conditions when the other layer remains operational.In contrast, under concurrent disruption the benefit of interconnection largely disappears across both anthropogenic and flood scenarios. This is most evident under widespread exposure, particularly compound flooding, where losses are highest (cumulative loss reaching about 75$\%$) due to its overlap with dense urban cores. Fluvial flooding is typically confined to river corridors and adjacent banks, producing localized exposure that is less likely to disrupt both modes and major transfer opportunities at the same time; therefore, concurrent exposure across the system is limited especially in bus and multimodal system.

Interconnected multimodal systems exhibit greater robustness to mode-specific disruptions because intermodal transfer links create structural flexibility that can be used when one mode is impaired. When subway (or bus) edges fail, passengers and flows can shift between modes at transfer points \cite{li2025adaptive}, which preserves reachability and reduces fragmentation by opening additional feasible paths and relieving pressure on bottlenecks within the affected unimodal layer\cite{li2025adaptive,zhang2024analysis,xu2023interconnectedness}. More broadly, this mechanism is consistent with prior findings that interdependence can enhance robustness by providing alternative pathways in coupled systems\cite{li2017networked,amico2024adapting}. However, coupling offers limited protection under concurrent-disruptions, because interdependent systems can experience cross-layer failure propagation when disruptions affect multiple modes simultaneously. When targeted attacks or flooding disable components in both modes and disrupt shared transfer locations, cross-mode substitution is severely constrained and system-level degradation can be rapid \cite{chen2025cascading,buldyrev2010catastrophic}.

A similar pattern emerges in passenger impacts when flood effects are evaluated across the subway, bus, and multimodal systems. In the subway system, flooding causes substantial passenger losses across all hazard types. In the bus system, losses are also substantial, except under fluvial flooding, where impacts remain comparatively modest. By contrast, the multimodal system exhibits markedly smaller passenger losses under isolated flood hazards, indicating that interconnection helps preserve service when impacts remain limited in extent. This advantage, however, weakens sharply under compound flooding, during which passenger losses in the multimodal system rise to levels that exceed those in the unimodal systems. In conclusion, these results show that multimodal interconnection can reduce passenger losses under isolated flood hazards, but provides much less protection when flooding becomes spatially extensive and jointly disrupts both modes.

We note several limitations of this work for future research. First, event-based flood hazard validation is limited by the availability of domain-wide observations; consistent measurements of flood extent and water depth are needed to constrain uncertainty in modeled footprints and dynamics \cite{dasgupta2022simple}. Second, our quantification of system resilience is based on the network topology and passenger-weighted metrics rather than an agent based simulation, thus limiting the representation of capacity constraints, dispatching, re-routing, congestion spill-backs, or traveler behavioral adaptation during disruptions \cite{li2025adaptive,mo2022inferring}, all of which can influence losses during peak periods. Third, given the seasonal and weather-related variability in ridership, future work could compare disruption patterns across seasons to better understand temporal differences in baseline flows and flood impacts \cite{kashfi2016modelling}. Here, however, we use a fixed demand profile \cite{massdot_mbta_bus_ridership_timeperiod_season_route_line_stop_fall, massdot_fall2024_mbta_rail_ridership_hour_route_stop} based on Fall 2024 conditions, a high-demand period with the largest sustained ridership in 2024. Consequently, our estimates may not fully reflect system impacts under other seasonal demand conditions. Extending the analysis across multiple seasons and evaluating simulations against reconstructed historical flood events would strength the generalizability of our results.

While this study focuses on Massachusetts Bay Transportation Authority (MBTA) transit systems, the framework is readily adaptable to other cities with multimodal public transit systems. It requires (i) multimodal transit network geometry and transfer structure, (ii) ridership or demand to construct passenger-weighted networks, and (iii) high-resolution, time-varying flood inundation data to represent hazard dynamics. With these inputs, the same analysis can quantify how multimodal coupling changes robustness under mode-specific versus concurrent disruptions and can provide restoration outcomes under alternative repair pathways. Absolute losses may vary with local topology, transfer connectivity, and flood exposure, but the central takeaway is expected to be generalizable. 

In conclusion, our framework offers actionable guidance for city planners and transit agencies to strengthen multimodal resilience. Under localized, mode-specific disruptions, agencies can amplify cross-mode substitution by expanding bus-bridging service \cite{jin2014enhancing} on major corridors and by protecting the transfer infrastructure and key connectors that enable passengers to switch between modes. However, when disruptions are widespread and concurrent, and the interconnected multimodal system becomes highly fragile, resilience strategies should shift toward safeguarding and rapidly restoring a small set of high-leverage rail links, road corridors, and transfer hubs that sustain passenger-centric connectivity. As cities prioritize sustainable and resilient mobility, our framework helps identify where targeted, high-impact investments can most effectively reduce systemic vulnerability and support broader urban resilience. Beyond the bus–rail context, this work also provides broader insight into the resilience of interdependent infrastructure systems by showing how such systems can be modeled and evaluated under natural and anthropogenic hazards.

\section*{Method}
\subsection*{Transit systems modeling and performance evaluation}

We represent the Massachusetts Bay Transportation Authority (MBTA) transit system as three directed networks: two unimodal networks, consisting of the subway and bus systems separately, and one interconnected multimodal network, formed by integrating subway and bus services through transfer links. In all cases, nodes represent stops or stations, and directed edges represent feasible passenger movements in the direction of service.

Ridership data from MBTA \cite{massdot_mbta_bus_ridership_timeperiod_season_route_line_stop_fall, massdot_fall2024_mbta_rail_ridership_hour_route_stop} are used to quantify passenger demand and to assign passenger-flow weights on the bus and subway networks. We focused on the Fall 2024 season as it represents a high-demand period and contains the largest sustained ridership in 2024, as reflected in both monthly totals and average weekday rides (Fig.~S1a-b). The ridership product provides typical hourly values for each stop/station, reported separately for weekdays and weekends. Each hourly value is a seasonal mean, i.e., for a given hour, ridership is averaged across all days of the same day type within the season. The hourly profiles span the service day from 06:00 am in the morning to midnight (Fig.~S1c). For both modes, the dataset includes average boardings (on), alightings (off), and associated flows, together with spatial attributes (e.g., stop/station coordinates and route/line geometry) (\cite{massgis_mbta_bus_routes_and_stops,massgis_mbta_rapid_transit_lines}). The daily profiles show clear commute peaks, with bus demand peaking around 07:00 and 16:00, and subway demand peaking around 08:00 and 17:00 (Fig.~S1c). The bus system contains more than 130 routes, but coverage varies by route, hour, and day type. To limit sparsity effects, we retained only routes with sustained observations across a large fraction of their stops and across most operating hours, and excluded routes with highly intermittent data.

\textbf{Unimodal subway network.} The rail rapid transit system comprises four lines (Red, Green, Blue, and Orange) is modeled as a directed, weighted network 
$G^{\mathrm{sub}}(N^{\mathrm{sub}},E^{\mathrm{sub}})$ with $N^{\mathrm{sub}}=118$ stations and $E^{\mathrm{sub}}=238$ directed track edges (Fig. \ref{fig:2}a). Nodes correspond to subway stations, and directed edges represent track connections in the direction of service. Each directed edge $(i\rightarrow j)$ is weighted by passenger flow, defined as the number of riders traveling from station $i$ to the adjacent station $j$ along that track segment. Despite its compact size, this unimodal subway network serves approximately $\sim$500{,}000 riders per weekday (Fig.~S1b) and the observed peak demand occurs around 08:00 and 17:00 (Fig.~S1c). 

\textbf{Unimodal bus network.} The bus system has broad spatial coverage and connects outlying neighborhoods to the rapid transit core. It is modeled as a directed, weighted network 
$G^{\mathrm{bus}}(N^{\mathrm{bus}},E^{\mathrm{bus}})$ with $N^{\mathrm{bus}}=3,553$ nodes and $E^{\mathrm{bus}}=6,570$ directed edges across 130 routes (Fig. \ref{fig:2}b). Nodes correspond to bus stops. Directed edges connect consecutive stops along the route direction and is weighted by the mean passenger flow along that segment. On weekdays, this unimodal bus network carries $\sim$300{,}000 passengers per day(Fig.~S1b) and peak demand occurs during the morning (07:00--08:00) and evening (16:00--17:00) commuting periods (Fig.~S1c).

\textbf{Multimodal system.} The interconnected multimodal system is constructed by coupling the unimodal bus and subway networks, as shown in Eq.~\ref{eq:1}. This integrated network represents the multimodal rail--bus transit system by explicitly incorporating transfer opportunities between modes:
\begin{equation}
G^{\mathrm{int}} = \left(N^{\mathrm{bus}}\cup N^{\mathrm{sub}},\; E^{\mathrm{bus}}\cup E^{\mathrm{sub}}\cup E^{\mathrm{tr}}\right),
\label{eq:1}
\end{equation}
where $E^{\mathrm{tr}}$ is the set of directed transfer edges linking bus stops to nearby subway stations. We include $E^{\mathrm{tr}}=198$ transfer edges to represent walking and transfer opportunities between modes (bus$\rightarrow$subway and subway$\rightarrow$bus) (Fig. \ref{fig:2}c). The resulting interconnected multimodal therefore contains the union of the bus and subway nodes and edges, augmented by these transfer links. Transfer-edge weights are derived from observed ridership: each bus$\rightarrow$subway transfer edge is weighted by bus alightings at the stop, whereas each subway$\rightarrow$bus transfer edge is weighted by bus boardings at the stop. The highest-importance transfer connections are concentrated around major subway hubs and high-connectivity bus stops, reflecting the principal passenger exchange points between modes.

\textbf{System performance.} We measured system performance using passenger-flow-weighted global efficiency, a passenger-centric metric that averages the inverse of directed weighted shortest-path distances while prioritizing passenger-serving links (Eq.\ref{eq:2})\cite{latora2001efficient,xing2017vulnerability,martello2021evaluation}. For each directed edge $(i\rightarrow j)\in E$, we assign a dimensionless traversal cost that is inversely proportional to passenger flow:
\begin{equation}
w_{ij}=\frac{q_{\max}}{q_{ij}}
\label{eq:2}
\end{equation}
where $q_{ij}$ is the passenger flow on edge $(i\rightarrow j)$ and $q_{\max}=\max_{(i\rightarrow j)\in E} q_{ij}$ is the maximum directed-link flow in the corresponding network. This inverse-flow weighting assigns lower cost to links that carry more passengers, so shortest paths preferentially use high-throughput corridors \cite{martello2021evaluation}. Unlike delay-based performance measures used in prior transportation resilience studies \cite{ganin2017resilience}, this metric directly captures how efficiently passengers can move across the network while accounting for loss of reachability under disruption

Let $d_{ij}$ denote the directed weighted shortest-path distance from node $i$ to node $j$ with edge costs ($w_{ij}$). We define the passenger-flow--weighted global efficiency of a directed network ($G$) as
\begin{equation}
e(G)=\frac{1}{N(N-1)}\sum_{i\neq j}\frac{1}{d_{ij}}
\label{eq:3}
\end{equation}
where $N$ is the number of nodes in a given network system. If $j$ is unreachable from $i$ in the directed network, we set $d_{ij}=\infty$ so the contribution is zero. This definition preserves directionality and yields an measure of system-wide passenger-serving connectivity under disruption.

\subsection*{Network failure and recovery based on topology}
We quantify vulnerability and recoverability of transit systems via progressive edge removal (failure) and progressive edge restoration (recovery). We perturb edges rather than nodes because flood-driven service interruption is most directly expressed as the loss of operability of corridors \cite{massobrio2024topological,martello2021evaluation}, road segments for bus service and track segments for rail service---rather than the loss of stops or stations, which are often located above ground level or otherwise protected against flooding. Failure of the link between two stations renders the connection unusable and can effectively make the adjacent stations inoperative in terms of network connectivity, thereby capturing station vulnerability through link disruption. This effect is not captured if stations alone are perturbed, because a station can remain present while its connecting links are non-functional. So during pertubation, the directionality is preserved, and the node set is kept fixed. After each perturbation, we recompute system performance, $e(G)$, on the resulting network and define the retained performance ratio ($\eta_{G_i} $) as:
\begin{equation}
\eta_{G_i} \;=\; \frac{e(G_i)}{e(G_0)},
\label{eq:4}
\end{equation}
where $G_0$ denotes the intact network. We conduct the full failure--recovery analysis separately for the morning peak (08{:}00--09{:}00) and the evening peak (17{:}00--18{:}00).

Starting from $G_0$, we remove one directed edge per step until all original edges have been removed, producing a sequence $\{G_i\}_{i=0}^{E_0}$, where $E_0=E(G_0)$. This progressive-removal framework is commonly used to evaluate robustness under random disruption and targeted attack \cite{massobrio2024topological,yadav2020resilience,albert2000error}. Recovery follows the same stepwise logic. It begins from the fully disrupted state $G_{E_0}$ (with all original edges removed) and restores one directed edge per step until the intact network $G_0$ is recovered. The failure and recovery order is defined by four edge-prioritization strategies. Firstly for random failure ($\mathrm{Rand}_f$), edges are removed in a uniformly random order (a random permutation of the $E_0$ edges) \cite{albert2000error}. For random recovery ($\mathrm{Rand}_r$), edges are restored in a uniformly random order. Since outcomes vary across realizations, we performed the random experiments for $50$ independent permutations and summarize uncertainty across ensemble. Secondly, in targeted disruption based on operational importance, high-flow failure ($\mathrm{HF}_f$) removes edges in descending order of passenger flow $q_{ij}$, concentrating disruption on the highest-ridership corridors. This strategy is flow-driven and does not depend on topology. The corresponding high-flow recovery ($\mathrm{HF}_r$) restores edges in the same descending-flow order, prioritizing passenger-carrying backbone links\cite{motter2002cascade}.

For targeted disruption based on structural importance, edge betweenness-based failure ($\mathrm{BC}_f$) removes edges in descending order of directed, unweighted edge betweenness centrality, targeting links that lie on many shortest directed paths \cite{girvan2002community,yadav2020resilience,bhatia2015network}. We use the unweighted definition so that betweenness reflects network structure rather than passenger volumes. The corresponding betweenness-based recovery ($\mathrm{BC}_r$) restores edges in the same descending-betweenness order to rapidly reconnect shortest-path structure. We compute edge betweenness, $C_B(e)$ as
\begin{equation}
C_B(e) = \sum_{\substack{s, t\in V\\ s\neq t}} \frac{\sigma_{st}(e)}{\sigma_{st}},
\end{equation}
where $\sigma_{st}$ is the number of shortest directed paths from $s$ to $t$ (by hop count) and $\sigma_{st}(e)$ counts those that traverse edge $e$.

Finally, to combine operational importance (flow) and structural importance (edge betweenness), we define a Pareto-based ranking strategy\cite{deb2002fast} ($\mathrm{Rank}_f$, $\mathrm{Rank}_r$). Edges are ranked using Pareto dominance over two \emph{higher-is-better} criteria: passenger flow $q_{ij}$ and edge betweenness $C_B(e)$. Each criterion is normalized to $[0,1]$ within a network and peak period. Edge $e_i$ dominates $e_j$ if it is no worse on both criteria and strictly better on at least one:
\begin{equation}
\text{flow}_i \ge \text{flow}_j \ \land\  bc_i \ge bc_j,
\quad \text{with at least one strict inequality.}
\end{equation}
We then define a dominance score ${S}(i)$, and remove edges (failure) or restore edges (recovery) based on its descending order.
\begin{equation}
\mathrm{S}(i) = \frac{\left|\left\{j\neq i : i \succ j\right\}\right|}{|E_0|-1} \in [0,1],
\end{equation}
 
\subsection*{Flood hazard modeling}

Flood hazard across the Greater Boston metropolitan region is simulated using MIKE+ \cite{dhi_mikeplus}, a hydrodynamic modeling framework that solves the full two-dimensional shallow water equations using an implicit finite-difference numerical scheme \cite{dhi20171d}. The model domain encompasses the municipalities of Boston, Brookline, Cambridge, Everett, Somerville, and Malden, which collectively represent the core urbanized area of Greater Boston. Topographic information is represented at 5m spatial resolution to adequately capture the region’s highly heterogeneous urban terrain. A 5m digital elevation model (DEM) is constructed from the USGS National Elevation Dataset (3DEP, 1/9 arc-second resolution) \cite{USGS3DEP_1over9arcsecDEM} (Fig.S3c). This resolution is selected to balance computational efficiency with the need to resolve fine-scale topographic controls on overland flow and inundation pathways. The hydrodynamic model is configured using an unstructured triangular irregular network (TIN) mesh to accurately represent terrain variability. Mesh element areas range from 1 m$^2$ in hydraulically sensitive and densely urbanized areas to 200 m$^2$ in less complex regions, ensuring numerical stability and spatial accuracy across the domain. Surface roughness is parameterized using Manning’s roughness coefficients, derived from land use/land cover (LULC) classifications obtained from the ESA WorldCover dataset (Fig.S3d)\cite{zanaga2022esa}. These spatially distributed roughness values are used to represent variations in flow resistance. The MIKE+ model is configured to simulate pluvial, fluvial, and coastal scenarios corresponding to 100-year return period events using different types of inputs (Table S2).

The pluvial flood scenario is configured using the 100 year, 24 h rainfall intensity derived from ERA5 Land reanalysis at 0.1$^{\circ}$ spatial resolution \cite{munoz2021era5}. We construct a 100 year design hyetograph through flood frequency analysis using a Generalized Extreme Value (GEV) distribution (Fig. S4a,b) \cite{lettenmaier1987effect}, following the procedure described in Note S2. To represent urban drainage controls on pluvial inundation, we explicitly model the stormwater drainage network for the Greater Boston area using infrastructure data compiled from multiple municipal agencies \cite{bwsc_maproom,brookline_stormwater_information,cambridge_axisgis,somerville_stormwater_management,everett_storm_sewer_map,malden_stormwater_system}. The network comprises 54360 manholes, 54968 storm drain pipes, and 714 outfalls discharging to receiving waters including rivers, ponds, and the ocean (Fig. S3a-b). An isolated pluvial case is simulated by applying the extreme precipitation as a boundary condition while river boundary conditions and tidal influences are excluded. Flow within the drainage network is simulated using the 1-D shallow water equations and is dynamically coupled to 2-D surface flow governed by the 2-D shallow water equations, enabling exchanges between the subsurface conveyance system and overland inundation (Eq~\ref{eq:8}).

\begin{equation}\label{eq:8}
\frac{\partial \mathbf{U}}{\partial t}+\frac{\partial \mathbf{F(U)}}{\partial x}+\frac{\partial \mathbf{G(U)}}{\partial y}=\mathbf{S(U)}
\end{equation}
where, 
\[
\mathbf{U} = \begin{bmatrix}
h \\
hu \\
hv
\end{bmatrix},
\quad
\mathbf{F}(\mathbf{U}) = \begin{bmatrix}
hu \\
hu^2 + \frac{1}{2}gh^2 \\
huv
\end{bmatrix},
\quad
\mathbf{G}(\mathbf{U}) = \begin{bmatrix}
hv \\
huv \\
hv^2 + \frac{1}{2}gh^2
\end{bmatrix},
\quad
\mathbf{S}(\mathbf{U}) = \begin{bmatrix}
0 \\
-gh \frac{\partial z}{\partial x} + S_x \\
-gh \frac{\partial z}{\partial y} + S_y
\end{bmatrix}
\]
where $U$ represents the state vector containing the conserved quantities, $F(U)$ and 
$G(U)$ are the flux vectors in the $x$ and $y$ directions, respectively. $S(U)$ is the source term vector accounting for bed slope and other forces.

To quantify riverine overflow within the city, the fluvial flood model is driven by an upstream inflow boundary condition specified at the Charles River cross section upstream of the Greater Boston area. Observed discharge records from the Waltham in situ gauging station are used as the baseline streamflow dataset \cite{usgs_01104500_waltham}. A 24 h, 100 year design hydrograph is derived via flood frequency analysis using a Generalized Extreme Value distribution, as described in Note S3 (Fig. S4c-d). Channel geometry is represented using river cross sections in the 1-D hydraulic domain, which is then coupled to the 2-D overland flow domain through a lateral exchange formulation (Eq~\ref{eq:8}). Flow contributions from the storm drainage system and tidal water levels are excluded in this scenario to generate an isolated fluvial flood event.

The coastal flood scenario is developed by providing time-varying tidal water levels along the coastal boundary of the model domain. Tide water level observations are obtained from the NOAA tide gauge located at Boston, MA \cite{noaa_tides_8443970_waterlevels}. A 24 h, 100 year design tidal water-level time series is constructed using flood frequency analysis with a Generalized Extreme Value distribution, following the procedure described in Note S3 (Fig. S4e-f) . The isolated coastal scenario represents tidal flooding through the two-dimensional shallow water equations (Eq.~\ref{eq:8}). This configuration captures water-level-driven coastal inundation but does not account for wave-driven processes, including runup, overtopping, and nearshore wave transformation \cite{dave2025local,sanders2023large}. Consequently, the scenario is most representative of sheltered coastal settings such as Boston Harbor and may underestimate inundation and exposure along more wave-exposed open coastlines. To isolate coastal forcing, stormwater outfall contributions and upstream river inflows are excluded from this scenario.

All three hazard drivers (pluvial, fluvial, and coastal) are subsequently integrated within a single hydrodynamic modeling framework to simulate compound flooding and their interactions. Stormwater outfalls are hydraulically coupled to both river channels and the coastal boundary, enabling bidirectional exchange and capturing nonlinear feedbacks among drainage, river stage, and coastal water levels during compound events.

Model performance for each isolated scenario is evaluated against previously validated 100 year return period flood extent maps (Fig. S5)  from \cite{wing202430}. For the pluvial scenario, the simulated inundation achieves an overall accuracy of 0.88, a Cohen’s kappa of 0.42, and a weighted F1 score of 0.89. The fluvial and coastal scenarios achieve overall accuracies of 0.98 and 0.92, respectively, with weighted F1 scores of 0.98 and 0.92. Overall accuracy (Table. S3) is defined as the proportion of grid cells correctly classified as flooded or not flooded relative to the reference maps, while the kappa coefficient and weighted F1 score provide complementary measures that account for class imbalance and agreement beyond chance. Detailed explanation on validation is provided in (Note S4).

\subsection*{Flood-induced performance and passenger loss and targeted restoration}

We translate spatiotemporal flood hazard into network disruptions by mapping flood depth fields onto the physical rail-track and roadway centerline geometries provided by MBTA. For each hour of the flood simulation, we spatially overlay modeled flood depths with each transit link geometry and classify a directed edge as expose if any portion of the corresponding rail/road segment intersects a flood depth exceeding $0.3$~m. We adopt $0.3$~m as a functional disruption threshold because it marks the onset of substantial operational impairment in roadway traffic analyses prior to complete closure \cite{dave2025local,martinez2017new}. Edges exceeding this threshold are treated as non-functional (removed) for that flood hour. For each flood hazard (pluvial, fluvial, coastal, and compound), we construct an hour-specific disrupted network $G_t$ by removing the set of non-functional edges identified at flood hour $t$ from each transit system (subway, bus, and multimodal). We then compute weighted efficiency $e(G_t)$ and retained performance $\eta_{G_t}=e(G_t)/e(G_0)$ for each hour. 

In addition to network performance, we quantify flood-driven service degradation in terms of passengers served. For each system and each flood hour, we compute the total passengers served as the network-wide sum of observed boardings at all nodes (stations/stops) under the corresponding disrupted state. Passenger loss is then defined relative to baseline conditions as the difference (and percentage reduction) between passengers served during flooding and passengers served in the intact network for the same ridership hour. To capture the time-varying nature of flood inundation, we evaluate passenger loss under dynamic hourly flooding and report the distribution of percentage passenger loss at peak demand (morning peak, 08:00--09:00; evening peak, 17:00--18:00). This peak-period distribution characterizes the full range of potential passenger impacts arising from changing flood exposure over the event timeline.

To characterize recoverability under high-consequence disruptions, we identify the worst network state from flooding (minimum $\eta_{G_t}$), using the morning peak ridership data. These peak-period worst states define the initial damaged network for recovery experiments. Starting from each worst-state network ($G_{\mathrm{worst}}$), we iteratively restore the disrupted edges until the intact network is recovered, recomputing $\eta_{G_i}$ after each restoration step. We evaluate the same recovery prioritization strategies as in the topology-based experiments: random restoration, high-flow (operational) restoration, edge-betweenness (structural) restoration, and Pareto-based rank restoration. For the random strategy, we perform $50$ independent restoration sequences to quantify variability. Recoverability is summarized both by the recovery trajectory $\eta_{G_i}$ and by cumulative performance gain ($C_G^{\eta}$) (Eq. \ref{eq:9}) computed over the full restoration sequence. This procedure enables direct comparison of recovery policies across flood types and across the subway, bus, and interconnected multimodal network configurations.

\begin{equation}
C_G^{\eta}
\;=\;
\sum_{i=1}\left(\eta_{G_i}-\eta_{G_{\mathrm{worst}}}\right),
\label{eq:9}
\end{equation}

\subsection*{Robustness evaluation under mode-specific and concurrent disruptions}
To isolate how multimodal coupling shapes robustness, we evaluate disruption impacts in the interconnected multimodal (subway–bus) system under two disruption modes—mode-specific and concurrent—across random removals, targeted attacks, and flood-hazard disruptions. In the mode-specific experiment, disruption is restricted to a single layer within the multimodal system: we remove disrupted subway links while leaving all bus links and transfer connections available (subway mode-specific), and separately remove disrupted bus links while leaving all subway links and transfer connections available (bus mode-specific). This design quantifies the extent to which transit systems can continue to serve passengers through the non-disrupted mode. In the concurrent experiment, disruption is applied to both layers simultaneously within the multimodal system, such that all subway and bus links flagged as disrupted are removed in the same run. For direct comparison, we also compute losses in the corresponding isolated subway-only and bus-only networks by removing the same disrupted links within each unimodal network. To quantify performance degradation under each disruption mode, we summarize impacts over the disruption trajectory using cumulative performance loss ($C_L^{\eta}$) (Eq. \ref{eq:10}). 

\begin{equation}
C_L^{\eta} \;=\; \sum_{i=1}\left(1-\eta_{G_i}\right),
\label{eq:10}
\end{equation}
where $\eta_{G_i}$ is network efficiency after disruption step $i$.

% \begin{center}
% 	\url{https://www.ctan.org/pkg/booktabs}
% \end{center}

\section*{Data availability}
Datasets used in this study are obtained from open repositories and institutional/municipal data portals. Transit demand and network attributes are obtained from MassDOT/MBTA Fall 2024  for bus (\url{https://mbta-massdot.opendata.arcgis.com/datasets/MassDOT::mbta-bus-ridership-by-time-period-season-route-line-and-stop-fall/explore}) and rail (\url{https://gis.data.mass.gov/datasets/MassDOT::fall-2024-mbta-rail-ridership-by-hour-route-line-and-stop/explore}). Hourly precipitation at 0.1° spatial resolution is retrieved from the ERA5-Land reanalysis via the Copernicus Climate Data Store (\url{https://cds.climate.copernicus.eu/}. Streamflow observations used to construct the fluvial boundary condition are obtained from the USGS Waltham gauging station (\url{https://waterdata.usgs.gov/monitoring-location/USGS-01104500/}). Coastal water-level forcing is derived from sub-hourly observations at the NOAA Boston tide gauge (\url{https://tidesandcurrents.noaa.gov/waterlevels.html?id=8443970}). Additional dataset metadata and sources are summarized in Table~S1. All datasets used in this study are publicly available from the respective providers as indicated in their citations.

\section*{Code availability}

Python scripts used for the analysis and figure generation are publicly available on \url{https://github.com/danish0305/Multimodal-Interconnected-Transit-Network-Under-Compound-Disruptions}.

\section*{Main Figures}
\clearpage

\clearpage

\textbf{Figure 1: Resilience assessment of unimodal and multimodal transit systems under anthropogenic and flood-induced disruptions.}
 \textbf{(a)} Representations of bus, subway, and interconnected multimodal systems coupled by transfer connections. Nodes denote stops or stations, and directed edges denote service links; transfer links represent walking-based interchange between modes. \textbf{(b)} Harzard scenarios, including coastal, pluvial, fluvial, and compound flooding, as well as anthropogenic attacks on critical infrastructure. \textbf{(c)} Flood-induced disruption illustrated by flooded nodes and links (red shading and dashed links), producing closures that can affect multiple modes simultaneously. \textbf{(d)} Conceptual resilience curve showing system performance ($\eta$) declining from baseline ($\eta_{0}$) to a minimum ($\eta_{min}$) during disruption and recovering toward $\eta_{0}$ through staged restoration. $C_L^{\eta}$  and $C_G^{\eta}$ denotes cumulative performance loss  and gain, respectively.

\clearpage
%------------Figure---2---------------------------------------

\clearpage

\textbf{Figure 2: Topology-based failure and recovery of unimodal and multimodal transit systems.} \textbf{(a-c)} Network representations of the Massachusetts Bay Transportation Authority (MBTA) transit system: subway (a), bus (b), and multimodal (c). \textbf{(d-f)} Failure--recovery (resilience) curves for subway (d), bus (e), and interconnected multimodal systems (f). Solid curves (subscript $f$) denote the failure phase, during which edges are progressively removed, whereas dashed curves (subscript $r$) denote the recovery phase, during which edges are progressively restored. Rand, HF, BC, and Rank denote random, high-flow, betweenness-centrality, and rank-based edge removal/restoration strategies, respectively. Because the random strategy is stochastic, $Rand_f^{\mu}$ and $Rand_r^{\mu}$ represent the mean failure and recovery trajectories over repeated realizations. Insets zoom into the first 10\% of interventions to highlight early-stage performance sensitivity. Targeted (rank/high-flow) interventions drive the most severe performance loss and restoration; random repair is slowest.\textbf{(g)} Comparisons of cumulative performance losses ($C_L^{\eta}$) across transit systems. Bars compare three scenarios: (i) unimodal systems with disruptions (orange); (ii) multimodal systems with mode-specific disruptions, where only subway (left) or bus (right) edges are removed (blue), and (iii) multimodal systems with concurrent disruptions affecting both modes (gray). Interconnectedness reduces losses mode-specific disruptions  but leads to greater losses under concurrent disruptions.

%

%------------Figure---3--------------------------------------
% \newpage
\clearpage
%Structural and functional resilience of multimodal transport networks.

\clearpage

\textbf{Figure 3: Compound flooding drives the greatest exposure across subway, bus, and multimodal systems.} Spatial patterns of maximum flood depth with 100-year return period for \textbf{(a)} Pluvial. \textbf{(b)}  Coastal, \textbf{(c)}  Fluvial, and \textbf{(d)} Compound flooding across Boston, shown with the transportation network overlaid to highlight inundated road and rail segments. \textbf{(e)} The 24-h evolution of infrastructure exposure is quantified as the number of flooded edges for each flood type. The MBTA transit system experiences the highest exposure under compound flooding and the lowest exposure under fluvial flooding.
%------------Figure---4--------------------------------------------

\clearpage

\clearpage

\textbf{Figure 4: Flood-induced disruptions to MBTA transit systems and performance restoration via random and targeted repair strategies.} \textbf{(a)} Cumulative performance loss under pluvial, coastal, fluvial, and compound flooding for the subway (left) and bus (right) systems. Bars compare three cases: flood disruption in unimodal systems, mode-specific disruption in the multimodal system (floods only affect a single transportation mode),  and concurrent disruptions of both modes in the multimodal system. Flood-induced disruptions confined to a single mode in the multimodal system tend to cause lower cumulative losses than flooding in unimodal systems, whereas simultaneous disruptions across both modes tends to produce the largest cumulative losses. \textbf{(b)} Failure–recovery trajectories of system performance for the subway ($\eta_S$), bus ($\eta_B$), and multimodal system ($\eta_M$) across flood types. Red curves show performance loss over the 24-h flooding event, and black markers indicates the point of maximum performance loss. Recovery curves show the restoration of performance as flooded edges are repaired under random and targeted repair strategies. Targeted repairs generally restore system performance faster than random repairs, although the most effective strategy varies by mode and flood type.

%------------Figure---5---------------------
\clearpage

\clearpage

\textbf{Figure 5: Compound flooding drives the greatest ridership loss across the MBTA transit system.}
\textbf{(a--f)} Distributions of percentage ridership loss over a 24-h flood simulation for the subway \textbf{(a, d)}, bus \textbf{(b, e)}, and multimodal  \textbf{(c, f)} systems, evaluated at the morning peak \textbf{(a--c; solid)} and evening peak \textbf{(d--f; hatched)}. For each flood type (pluvial, fluvial, coastal, and compound), box--whisker plots show the median (center line) and interquartile range (box). Compound flooding produces the largest and most variable losses across all systems, whereas fluvial flooding yields lowest losses in the bus and multimodal systems but still causes measurable losses in the subway. \textbf{(g--i)} Hourly mean passengers served for the subway \textbf{(g)}, bus \textbf{(h)}, and multimodal \textbf{(i)} systems under each flood scenario (colored lines) relative to normal conditions (black dashed); compound flooding consistently produces the strongest disruption of peak service.

\clearpage

%%%%%%%%%%%%%%%% ACKNOWLEDGEMENTS %%%%%%%%%%%%%%%

\section*{Acknowledgments}
This research was supported by the U.S. Department of Defense Strategic Environmental Research and Development Program (SERDP) under award RC20-1183, with additional support from Northeastern University. The authors thank the current members of Northeastern University’s Sustainability and Data Sciences Laboratory (SDS Lab) for helpful discussions and feedback. The authors also gratefully acknowledge the Boston Water and Sewer Commission for providing stormwater drainage data used in this study.

\section*{Competing interests}
Authors declare no competing interests.
\section*{Author contributions}

Conceptualization: D.M.T., R.D., D.Z., A.R.G; Design of Experiments: D.M.T., R.D., D.Z.; Analysis: D.M.T., R.D., D.Z.; Writing - Original Draft: D.M.T., R.D., D.Z.; Writing -
Review \& Editing: D.M.T.,R.D., D.Z., A.R.G

\bibliographystyle{unsrtnat}
\bibliography{references}  %%% Uncomment this line and comment out the ``thebibliography'' section below to use the external .bib file (using bibtex) .

@article{dong2023characterizing,
  title={Characterizing resilience of flood-disrupted dynamic transportation network through the lens of link reliability and stability},
  author={Dong, Shangjia and Gao, Xinyu and Mostafavi, Ali and Gao, Jianxi and Gangwal, Utkarsh},
  journal={Reliability Engineering \& System Safety},
  volume={232},
  pages={109071},
  year={2023},
  publisher={Elsevier}
}

@article{zhou2019resilience,
  title={Resilience of transportation systems: concepts and comprehensive review},
  author={Zhou, Yaoming and Wang, Junwei and Yang, Hai},
  journal={IEEE Transactions on Intelligent Transportation Systems},
  volume={20},
  number={12},
  pages={4262--4276},
  year={2019},
  publisher={IEEE}
}

@article{yin2023integrated,
  title={An integrated resilience assessment model of urban transportation network: A case study of 40 cities in China},
  author={Yin, Kai and Wu, Jianjun and Wang, Weiping and Lee, Der-Horng and Wei, Yun},
  journal={Transportation Research Part A: Policy and Practice},
  volume={173},
  pages={103687},
  year={2023},
  publisher={Elsevier}
}

@article{ganin2019resilience,
  title={Resilience in intelligent transportation systems (ITS)},
  author={Ganin, Alexander A and Mersky, Avi C and Jin, Andrew S and Kitsak, Maksim and Keisler, Jeffrey M and Linkov, Igor},
  journal={Transportation Research Part C: Emerging Technologies},
  volume={100},
  pages={318--329},
  year={2019},
  publisher={Elsevier}
}

@article{lu2024traffic,
  title={Traffic resilience quantification based on macroscopic fundamental diagrams and analysis using topological attributes},
  author={Lu, Qing-Long and Sun, Wenzhe and Dai, Jiannan and Schm{\"o}cker, Jan-Dirk and Antoniou, Constantinos},
  journal={Reliability Engineering \& System Safety},
  volume={247},
  pages={110095},
  year={2024},
  publisher={Elsevier}
}

@article{sun2020multimodal,
  title={Multimodal transportation system protection against sea level rise},
  author={Sun, Jiayun and Chow, Aaron CH and Madanat, Samer Michel},
  journal={Transportation Research Part D: Transport and Environment},
  volume={88},
  pages={102568},
  year={2020},
  publisher={Elsevier}
}

@article{li2025flood,
  title={From flood-prone to flood-ready: The restoration-adaptation interplay in building resilient multimodal transport networks},
  author={Li, Chunhong and Jia, Bin and Wang, Weiping and Gao, Jianxi and Sol{\'e}-Ribalta, Albert and Borge-Holthoefer, Javier},
  journal={Reliability Engineering \& System Safety},
  pages={111737},
  year={2025},
  publisher={Elsevier}
}

@article{yang2025assessment,
  title={Assessment on resilience of urban agglomeration transportation system considering passenger choice and load-capacity factor},
  author={Yang, Zhicheng and Liu, Xiaobing and Wang, Jiangfeng and Yan, Xuedong and Shen, Rui and Huo, Zhengqi},
  journal={Reliability Engineering \& System Safety},
  volume={253},
  pages={110527},
  year={2025},
  publisher={Elsevier}
}

@article{liu2023resilience,
  title={Resilience assessment framework toward interdependent bus--rail transit network: Structure, critical components, and coupling mechanism},
  author={Liu, Bing and Liu, Xiaoyue and Yang, Yang and Chen, Xi and Ma, Xiaolei},
  journal={Communications in Transportation Research},
  volume={3},
  pages={100098},
  year={2023},
  publisher={Elsevier}
}

@article{yin2022structural,
  title={Structural characteristics analysis and cascading failure impact analysis of urban rail transit network: From the perspective of multi-layer network},
  author={Yin, Dezhi and Huang, Wencheng and Shuai, Bin and Liu, Hongyi and Zhang, Yue},
  journal={Reliability Engineering \& System Safety},
  volume={218},
  pages={108161},
  year={2022},
  publisher={Elsevier}
}

@article{auad2021resiliency,
  title={Resiliency of on-demand multimodal transit systems during a pandemic},
  author={Auad, Ramon and Dalmeijer, Kevin and Riley, Connor and Santanam, Tejas and Trasatti, Anthony and Van Hentenryck, Pascal and Zhang, Hanyu},
  journal={Transportation Research Part C: Emerging Technologies},
  volume={133},
  pages={103418},
  year={2021},
  publisher={Elsevier}
}

@article{jin2014enhancing,
  title={Enhancing metro network resilience via localized integration with bus services},
  author={Jin, Jian Gang and Tang, Loon Ching and Sun, Lijun and Lee, Der-Horng},
  journal={Transportation Research Part E: Logistics and Transportation Review},
  volume={63},
  pages={17--30},
  year={2014},
  publisher={Elsevier}
}

@article{liu2024resilience,
  title={Resilience-based post-disaster repair strategy for integrated public transit networks},
  author={Liu, Zhizhen and Sun, Daniel and Chen, Hong and Hao, Wei and Wang, Zhengwu and Tang, Feng},
  journal={Transportmetrica B: Transport Dynamics},
  volume={12},
  number={1},
  pages={1--25},
  year={2024},
  publisher={Taylor \& Francis}
}

@article{ma2019cascading,
  title={Cascading failures and vulnerability evolution in bus--metro complex bilayer networks under rainstorm weather conditions},
  author={Ma, Fei and Liu, Fei and Yuen, Kum Fai and Lai, Polin and Sun, Qipeng and Li, Xiaodan},
  journal={International journal of environmental research and public health},
  volume={16},
  number={3},
  pages={329},
  year={2019},
  publisher={MDPI}
}

@article{wang2023novel,
  title={A novel method to assess urban multimodal transportation system resilience considering passenger demand and infrastructure supply},
  author={Wang, Nanxi and Wu, Min and Yuen, Kum Fai},
  journal={Reliability Engineering \& System Safety},
  volume={238},
  pages={109478},
  year={2023},
  publisher={Elsevier}
}

@article{zhang2022exploring,
  title={Exploring cascading reliability of multi-modal public transit network based on complex networks},
  author={Zhang, Lin and Wen, Huiying and Lu, Jian and Lei, Da and Li, Shubin and Ukkusuri, Satish V},
  journal={Reliability Engineering \& System Safety},
  volume={221},
  pages={108367},
  year={2022},
  publisher={Elsevier}
}

@article{yadav2020resilience,
  title={Resilience of urban transport network-of-networks under intense flood hazards exacerbated by targeted attacks},
  author={Yadav, Nishant and Chatterjee, Samrat and Ganguly, Auroop R},
  journal={Scientific reports},
  volume={10},
  number={1},
  pages={10350},
  year={2020},
  publisher={Nature Publishing Group UK London}
}

@article{buldyrev2010catastrophic,
  title={Catastrophic cascade of failures in interdependent networks},
  author={Buldyrev, Sergey V and Parshani, Roni and Paul, Gerald and Stanley, H Eugene and Havlin, Shlomo},
  journal={Nature},
  volume={464},
  number={7291},
  pages={1025--1028},
  year={2010},
  publisher={Nature Publishing Group UK London}
}

@misc{dhi_mikeplus,
  author       = {{DHI}},
  title        = {MIKE+ by DHI},
  year         = 2023,
  url          = {https://www.dhigroup.com/technologies/mikepoweredbydhi/mikeplus},
  note         = {Accessed: 2026-01-02}
}

@article{dhi20171d,
  title={1D-2D MODELLING-User manual},
  author={DHI, MIKE FLOOD},
  journal={DHI Water \& Environment, H{\o}rsholm, Denmark},
  year={2017}
}

@misc{USGS3DEP_1over9arcsecDEM,
  author       = {{U.S. Geological Survey}},
  title        = {1/9 Arc-Second Digital Elevation Models (DEMs) -- USGS National Map 3D Elevation Program (3DEP) Downloadable Data Collection},
  year         = {2024},
  howpublished = {\url{https://data.usgs.gov/datacatalog/data/USGS:40e52270-5c4b-497d-987f-827e374becff}},
}

@article{tran2024connectivity,
  title={Connectivity in urbanscapes can cause unintended flood impacts from stormwater systems},
  author={Tran, Vinh Ngoc and Ivanov, Valeriy Y and Huang, Weichen and Murphy, Kevin and Daneshvar, Fariborz and Bednar, Jeff H and Alexander, G Aaron and Kim, Jongho and Wright, Daniel B},
  journal={Nature Cities},
  volume={1},
  number={10},
  pages={654--664},
  year={2024},
  publisher={Nature Publishing Group US New York}
}

@article{dave2025local,
  title={Local damages drive network-wide costs in compound flood-prone coastal city},
  author={Dave, Raviraj and Sen, Sushobhan and Maji, Avijit and Bhatia, Udit},
  journal={npj Urban Sustainability},
  volume={5},
  number={1},
  pages={102},
  year={2025},
  publisher={Nature Publishing Group UK London}
}

@inproceedings{shariee2020backwater,
  title={Backwater effect of tidal water level fluctuation and riverine discharge in an idealized river},
  author={Shariee, AMS Awang and Mohamad, IN and Lee, WK},
  booktitle={IOP conference series: Earth and environmental science},
  volume={498},
  number={1},
  pages={012055},
  year={2020},
  organization={IOP Publishing}
}

@article{chen2021impacts,
  title={Impacts of sea level rise on future storm-induced coastal inundations over massachusetts coast},
  author={Chen, Changsheng and Lin, Zhaolin and Beardsley, Robert C and Shyka, Tom and Zhang, Yu and Xu, Qichun and Qi, Jianhua and Lin, Huichan and Xu, Danya},
  journal={Natural Hazards},
  volume={106},
  number={1},
  pages={375--399},
  year={2021},
  publisher={Springer}
}

@article{martello2023estimating,
  title={Estimating coastal flood damage costs to transit infrastructure under future sea level rise},
  author={Martello, Michael V and Whittle, Andrew J},
  journal={Communications Earth \& Environment},
  volume={4},
  number={1},
  pages={137},
  year={2023},
  publisher={Nature Publishing Group UK London}
}

@article{sweet2018patterns,
  title={Patterns and projections of high tide flooding along the US coastline using a common impact threshold},
  author={Sweet, William William VanderVeer and Dusek, Greg and Obeysekera, JTB and Marra, John J},
  year={2018}}

@article{maymandi2022compound,
  title={Compound coastal, fluvial, and pluvial flooding during historical hurricane events in the Sabine--Neches Estuary, Texas},
  author={Maymandi, Nahal and Hummel, Michelle A and Zhang, Yu},
  journal={Water Resources Research},
  volume={58},
  number={12},
  pages={e2022WR033144},
  year={2022},
  publisher={Wiley Online Library}
}

@article{bhatia2015network,
  title={Network science based quantification of resilience demonstrated on the indian railways network},
  author={Bhatia, Udit and Kumar, Devashish and Kodra, Evan and Ganguly, Auroop R},
  journal={PloS one},
  volume={10},
  number={11},
  pages={e0141890},
  year={2015},
  publisher={Public Library of Science San Francisco, CA USA}
}

@article{massobrio2024topological,
  title={Topological assessment of recoverability in public transport networks},
  author={Massobrio, Renzo and Cats, Oded},
  journal={Communications Physics},
  volume={7},
  number={1},
  pages={108},
  year={2024},
  publisher={Nature Publishing Group UK London}
}

@article{koks2019global,
  title={A global multi-hazard risk analysis of road and railway infrastructure assets},
  author={Koks, Elco E and Rozenberg, Julie and Zorn, Conrad and Tariverdi, Mersedeh and Vousdoukas, Michalis and Fraser, Stuart Alexander and Hall, JW and Hallegatte, Stephane},
  journal={Nature communications},
  volume={10},
  number={1},
  pages={2677},
  year={2019},
  publisher={Nature Publishing Group UK London}
}

@article{liotta2025debate,
  title={The debate on growth versus environment at the urban scale},
  author={Liotta, Charlotte and van den Bergh, Jeroen},
  journal={Nature Cities},
  pages={1--8},
  year={2025},
  publisher={Nature Publishing Group US New York}
}

@article{shukla2022climate,
  title={Climate change 2022: Mitigation of climate change},
  author={Shukla, Priyadarshi R and Skea, Jim and Slade, Raphael and Al Khourdajie, Alaa and van Diemen, Ren{\'e}e and McCollum, David and Pathak, Minal and Some, Shreya and Vyas, Purvi and Fradera, Roger and others},
  journal={Contribution of working group III to the sixth assessment report of the Intergovernmental Panel on Climate Change},
  volume={10},
  pages={9781009157926},
  year={2022},
  publisher={Cambridge University Press Cambridge, UK}
}

@article{pandey2025rising,
  title={Rising infrastructure inequalities accompany urbanization and economic development},
  author={Pandey, Bhartendu and Brelsford, Christa and Seto, Karen C},
  journal={Nature Communications},
  volume={16},
  number={1},
  pages={1193},
  year={2025},
  publisher={Nature Publishing Group UK London}
}

@article{li2025adaptive,
  title={Adaptive capacity for multimodal transport network resilience to extreme floods},
  author={Li, Chunhong and Wang, Weiping and Sol{\'e}-Ribalta, Albert and Borge-Holthoefer, Javier and Jia, Bin and Liu, Zhiyuan and Yu, Bin and Gao, Ziyou and Gao, Jianxi},
  journal={Nature Sustainability},
  pages={1--12},
  year={2025},
  publisher={Nature Publishing Group UK London}
}

@article{xu2023interconnectedness,
  title={Interconnectedness enhances network resilience of multimodal public transportation systems for Safe-to-Fail urban mobility},
  author={Xu, Zizhen and Chopra, Shauhrat S},
  journal={Nature communications},
  volume={14},
  number={1},
  pages={4291},
  year={2023},
  publisher={Nature Publishing Group UK London}
}

@article{adshead2024climate,
  title={Climate threats to coastal infrastructure and sustainable development outcomes},
  author={Adshead, Daniel and Paszkowski, Amelie and Gall, Sarah S and Peard, Alison M and Adnan, Mohammed Sarfaraz Gani and Verschuur, Jasper and Hall, Jim W},
  journal={Nature Climate Change},
  volume={14},
  number={4},
  pages={344--352},
  year={2024},
  publisher={Nature Publishing Group UK London}
}

@article{zeng2025unveiling,
  title={Unveiling city jam-prints of urban traffic based on jam patterns},
  author={Zeng, Guanwen and Serok, Nimrod and Lieberthal, Efrat Blumenfeld and Duan, Jinxiao and Liu, Shiyan and Sui, Shaobo and Li, Daqing and Havlin, Shlomo},
  journal={Communications Physics},
  volume={8},
  number={1},
  pages={121},
  year={2025},
  publisher={Nature Publishing Group UK London}
}

@report{ASCE_IRC_2025,
  author       = {{American Society of Civil Engineers}},
  title        = {2025 Report Card for America's Infrastructure: Full Report},
  year         = {2025},
  month        = mar,
  institution  = {American Society of Civil Engineers},
  url          = {https://infrastructurereportcard.org/wp-content/uploads/2025/03/Full-Report-2025-Natl-IRC-WEB.pdf},
  }

@article{loreti2022local,
  title={Local impacts on road networks and access to critical locations during extreme floods},
  author={Loreti, Simone and Ser-Giacomi, Enrico and Zischg, Andreas and Keiler, Margreth and Barthelemy, Marc},
  journal={Scientific reports},
  volume={12},
  number={1},
  pages={1552},
  year={2022},
  publisher={Nature Publishing Group UK London}
}

@article{kasmalkar2020floods,
  title={When floods hit the road: Resilience to flood-related traffic disruption in the San Francisco Bay Area and beyond},
  author={Kasmalkar, Indraneel G and Serafin, Katherine A and Miao, Yufei and Bick, I Avery and Ortolano, Leonard and Ouyang, Derek and Suckale, Jenny},
  journal={Science advances},
  volume={6},
  number={32},
  pages={eaba2423},
  year={2020},
  publisher={American Association for the Advancement of Science}
}

@article{martello2021evaluation,
  title={Evaluation of climate change resilience for Boston’s rail rapid transit network},
  author={Martello, Michael V and Whittle, Andrew J and Keenan, Jesse M and Salvucci, Frederick P},
  journal={Transportation Research Part D: Transport and Environment},
  volume={97},
  pages={102908},
  year={2021},
  publisher={Elsevier}
}

@article{munoz2021era5,
  title={ERA5-Land: A state-of-the-art global reanalysis dataset for land applications},
  author={Mu{\~n}oz-Sabater, Joaqu{\'\i}n and Dutra, Emanuel and Agust{\'\i}-Panareda, Anna and Albergel, Cl{\'e}ment and Arduini, Gabriele and Balsamo, Gianpaolo and Boussetta, Souhail and Choulga, Margarita and Harrigan, Shaun and Hersbach, Hans and others},
  journal={Earth system science data},
  volume={13},
  number={9},
  pages={4349--4383},
  year={2021},
  publisher={Copernicus Publications G{\"o}ttingen, Germany}
}

@article{lettenmaier1987effect,
  title={Effect of regional heterogeneity on flood frequency estimation},
  author={Lettenmaier, Dennis P and Wallis, James R and Wood, Eric F},
  journal={Water resources research},
  volume={23},
  number={2},
  pages={313--323},
  year={1987},
  publisher={Wiley Online Library}
}

@article{xing2017vulnerability,
  title={Vulnerability analysis of urban rail transit based on complex network theory: a case study of Shanghai Metro},
  author={Xing, Yingying and Lu, Jian and Chen, Shengdi and Dissanayake, Sunanda},
  journal={Public Transport},
  volume={9},
  number={3},
  pages={501--525},
  year={2017},
  publisher={Springer}
}

@article{latora2001efficient,
  title={Efficient behavior of small-world networks},
  author={Latora, Vito and Marchiori, Massimo},
  journal={Physical review letters},
  volume={87},
  number={19},
  pages={198701},
  year={2001},
  publisher={APS}
}

@article{albert2000error,
  title={Error and attack tolerance of complex networks},
  author={Albert, R{\'e}ka and Jeong, Hawoong and Barab{\'a}si, Albert-L{\'a}szl{\'o}},
  journal={nature},
  volume={406},
  number={6794},
  pages={378--382},
  year={2000},
  publisher={Nature Publishing Group UK London}
}

@article{motter2002cascade,
  title={Cascade-based attacks on complex networks},
  author={Motter, Adilson E and Lai, Ying-Cheng},
  journal={Physical Review E},
  volume={66},
  number={6},
  pages={065102},
  year={2002},
  publisher={APS}
}

@article{girvan2002community,
  title={Community structure in social and biological networks},
  author={Girvan, Michelle and Newman, Mark EJ},
  journal={Proceedings of the national academy of sciences},
  volume={99},
  number={12},
  pages={7821--7826},
  year={2002},
  publisher={The National Academy of Sciences}
}

@article{deb2002fast,
  title={A fast and elitist multiobjective genetic algorithm: NSGA-II},
  author={Deb, Kalyanmoy and Pratap, Amrit and Agarwal, Sameer and Meyarivan, TAMT},
  journal={IEEE transactions on evolutionary computation},
  volume={6},
  number={2},
  pages={182--197},
  year={2002},
  publisher={Ieee}
}

@article{zhang2024analysis,
  title={Analysis of multi-modal public transportation system performance under metro disruptions: A dynamic resilience assessment framework},
  author={Zhang, Li and Chen, Tingting and Liu, Zhongshan and Yu, Bin and Wang, Yunpeng},
  journal={Transportation Research Part A: Policy and Practice},
  volume={183},
  pages={104077},
  year={2024},
  publisher={Elsevier}
}

@article{logan2022risk,
  title={Risk science offers an integrated approach to resilience},
  author={Logan, Tom McLeod and Aven, Terje and Guikema, Seth David and Flage, Roger},
  journal={Nature Sustainability},
  volume={5},
  number={9},
  pages={741--748},
  year={2022},
  publisher={Nature Publishing Group UK London}
}

@article{gao2016universal,
  title={Universal resilience patterns in complex networks},
  author={Gao, Jianxi and Barzel, Baruch and Barab{\'a}si, Albert-L{\'a}szl{\'o}},
  journal={Nature},
  volume={530},
  number={7590},
  pages={307--312},
  year={2016},
  publisher={Nature Publishing Group UK London}
}

@article{gu2020performance,
  title={Performance of transportation network under perturbations: Reliability, vulnerability, and resilience},
  author={Gu, Yu and Fu, Xiao and Liu, Zhiyuan and Xu, Xiangdong and Chen, Anthony},
  journal={Transportation Research Part E: Logistics and Transportation Review},
  volume={133},
  pages={101809},
  year={2020},
  publisher={Elsevier}
}

@article{pyatkova2019assessing,
  title={Assessing the knock-on effects of flooding on road transportation},
  author={Pyatkova, Katya and Chen, Albert S and Butler, David and Vojinovi{\'c}, Zoran and Djordjevi{\'c}, Slobodan},
  journal={Journal of environmental management},
  volume={244},
  pages={48--60},
  year={2019},
  publisher={Elsevier}
}

@article{ganin2017resilience,
  title={Resilience and efficiency in transportation networks},
  author={Ganin, Alexander A and Kitsak, Maksim and Marchese, Dayton and Keisler, Jeffrey M and Seager, Thomas and Linkov, Igor},
  journal={Science advances},
  volume={3},
  number={12},
  pages={e1701079},
  year={2017},
  publisher={American Association for the Advancement of Science}
}

@online{bwsc_maproom,
  author       = {{Boston Water and Sewer Commission}},
  title        = {Map Room},
  url          = {https://www.bwsc.org/environment-education/maproom},
}

@online{cambridge_axisgis,
  author       = {{City of Cambridge}},
  title        = {AxisGIS - CambridgeMA},
  url          = {https://www.axisgis.com/cambridgema/},
}

@online{malden_stormwater_system,
  author       = {{City of Malden}},
  title        = {Malden Stormwater System},
  url          = {https://www.cityofmalden.org/615/Malden-Stormwater-System},
}

@online{somerville_stormwater_management,
  author       = {{City of Somerville}},
  title        = {Stormwater Management},
  url          = {https://www.somervillema.gov/departments/programs/stormwater-management},
}

@online{everett_storm_sewer_map,
  author       = {{City of Everett}},
  title        = {Everett Storm Sewer Map},
  url          = {https://cityofeverett.com/document/everett-storm-sewer-map/},
  note         = {PDF available from the page}
}

@online{brookline_stormwater_information,
  author       = {{Town of Brookline}},
  title        = {Stormwater},
  url          = {https://www.brooklinema.gov/483/Stormwater-Information},
}

@misc{usgs_01104500_waltham,
  author       = {{U.S. Geological Survey}},
  title        = {Charles River at Waltham, MA (USGS-01104500): Monitoring Location},
  howpublished = {\url{https://waterdata.usgs.gov/monitoring-location/USGS-01104500/}},
    organization = {USGS Water Data for the Nation}
}

@misc{noaa_tides_8443970_waterlevels,
  author       = {{National Oceanic and Atmospheric Administration}},
  title        = {Water Levels, Station 8443970 (Boston, MA)},
  howpublished = {\url{https://tidesandcurrents.noaa.gov/waterlevels.html?id=8443970}},

}

@online{massdot_mbta_bus_ridership_timeperiod_season_route_line_stop_fall,
  author       = {{Office of Performance Management \& Innovation (OPMI), Massachusetts Department of Transportation (MassDOT)}},
  title        = {MBTA Bus Ridership by Time Period, Season, Route/Line, and Stop - Fall},
  year         = {2025},
  url          = {https://mbta-massdot.opendata.arcgis.com/datasets/MassDOT::mbta-bus-ridership-by-time-period-season-route-line-and-stop-fall/explore?showTable=true},
   note         = {MBTA Blue Book Open Data Portal dataset (date created: 2020-05-15; date updated: 2025-12-09).}
}

@online{massdot_fall2024_mbta_rail_ridership_hour_route_stop,
  author       = {{Massachusetts Department of Transportation (MassDOT)}},
  title        = {Fall 2024 MBTA Rail Ridership by Hour, Route/Line, and Stop},
  year         = {2025},
  url          = {https://gis.data.mass.gov/datasets/MassDOT::fall-2024-mbta-rail-ridership-by-hour-route-line-and-stop/explore},
  note         = {MassGIS Data Hub dataset (data updated April 4, 2025).}
}

@online{massgis_mbta_bus_routes_and_stops,
  author       = {{MassGIS (Bureau of Geographic Information)}},
  title        = {MBTA Bus Routes and Stops},
  url          = {https://open-data-massgis.hub.arcgis.com/datasets/mbta-bus-routes-and-stops}
}

@online{massgis_mbta_rapid_transit_lines,
  author       = {{MassGIS (Bureau of Geographic Information)}},
  title        = {MBTA Rapid Transit Lines and Stations},
  url          = {https://open-data-massgis.hub.arcgis.com/datasets/mbta-rapid-transit-lines/explore}
}

@article{zanaga2022esa,
  title={ESA WorldCover 10 m 2021 v200},
  author={Zanaga, Daniele and Van De Kerchove, Ruben and Daems, Dirk and De Keersmaecker, Wanda and Brockmann, Carsten and Kirches, Grit and Wevers, Jan and Cartus, Oliver and Santoro, Maurizio and Fritz, Steffen and others},
  year={2022},
  publisher={Zenodo}
}

@article{martinez2017new,
  title={A new experiments-based methodology to define the stability threshold for any vehicle exposed to flooding},
  author={Martinez-Gomariz, Eduardo and Gomez, Manuel and Russo, Beniamino and Djordjevi{\'c}, Slobodan},
  journal={Urban Water Journal},
  volume={14},
  number={9},
  pages={930--939},
  year={2017},
  publisher={Taylor \& Francis}
}

@article{li2017networked,
  title={Networked microgrids for enhancing the power system resilience},
  author={Li, Zhiyi and Shahidehpour, Mohammad and Aminifar, Farrokh and Alabdulwahab, Ahmed and Al-Turki, Yusuf},
  journal={Proceedings of the IEEE},
  volume={105},
  number={7},
  pages={1289--1310},
  year={2017},
  publisher={IEEE}
}

@article{amico2024adapting,
  title={Adapting to disruptions: Managing supply chain resilience through product rerouting},
  author={Amico, Ambra and Verginer, Luca and Casiraghi, Giona and Vaccario, Giacomo and Schweitzer, Frank},
  journal={Science advances},
  volume={10},
  number={3},
  pages={eadj1194},
  year={2024},
  publisher={American Association for the Advancement of Science}
}

@article{chen2025cascading,
  title={Cascading failures in interdependent transportation networks: A generalized coupled map lattice model with intermodal dynamics},
  author={Chen, Biao and Wu, Jianjun and Chen, Yanyan and Lee, Der-Horng and He, Zhengbing},
  journal={Physica A: Statistical Mechanics and its Applications},
  pages={130836},
  year={2025},
  publisher={Elsevier}
}

@article{mo2022inferring,
  title={Inferring passenger responses to urban rail disruptions using smart card data: A probabilistic framework},
  author={Mo, Baichuan and Koutsopoulos, Haris N and Zhao, Jinhua},
  journal={Transportation Research Part E: Logistics and Transportation Review},
  volume={159},
  pages={102628},
  year={2022},
  publisher={Elsevier}
}

@article{dasgupta2022simple,
  title={A simple framework for calibrating hydraulic flood inundation models using Crowd-sourced water levels},
  author={Dasgupta, Antara and Grimaldi, Stefania and Ramsankaran, RAAJ and Pauwels, Valentijn RN and Walker, Jeffrey P},
  journal={Journal of Hydrology},
  volume={614},
  pages={128467},
  year={2022},
  publisher={Elsevier}
}

@article{kashfi2016modelling,
  title={Modelling and analysing effects of complex seasonality and weather on an area's daily transit ridership rate},
  author={Kashfi, Syeed Anta and Bunker, Jonathan M and Yigitcanlar, Tan},
  journal={Journal of transport geography},
  volume={54},
  pages={310--324},
  year={2016},
  publisher={Elsevier}
}

@article{bi2024assessing,
  title={Assessing flood resilience of urban rail transit systems: Complex network modelling and stress testing in a case study of London},
  author={Bi, Wei and Schooling, Jennifer and MacAskill, Kristen},
  journal={Transportation Research Part D: Transport and Environment},
  volume={134},
  pages={104263},
  year={2024},
  publisher={Elsevier}}

@article{wing202430,
  title={A 30 m global flood inundation model for any climate scenario},
  author={Wing, Oliver EJ and Bates, Paul D and Quinn, Niall D and Savage, James TS and Uhe, Peter F and Cooper, Anthony and Collings, Thomas P and Addor, Nans and Lord, Natalie S and Hatchard, Simbi and others},
  journal={Water Resources Research},
  volume={60},
  number={8},
  pages={e2023WR036460},
  year={2024},
  publisher={Wiley Online Library}
}

@article{sanders2023large,
  title={Large and inequitable flood risks in Los Angeles, California},
  author={Sanders, Brett F and Schubert, Jochen E and Kahl, Daniel T and Mach, Katharine J and Brady, David and AghaKouchak, Amir and Forman, Fonna and Matthew, Richard A and Ulibarri, Nicola and Davis, Steven J},
  journal={Nature sustainability},
  volume={6},number={1},pages={47--57},year={2023},publisher={Nature Publishing Group UK London}}





% \end{thebibliography}

\end{document}